\documentclass[lettersize,journal]{IEEEtran}
\usepackage{amsmath,amsfonts}
\usepackage[acronym]{glossaries}
\usepackage{algorithm}
\usepackage{algpseudocode}
\usepackage{bm}
\usepackage{array}
\usepackage[caption=false,font=footnotesize,labelfont=rm,textfont=rm]{subfig}
\usepackage{textcomp}
\usepackage{stfloats}
\usepackage{tabularx}
\usepackage{url}
\usepackage{overpic}
\usepackage{verbatim}
\usepackage{graphicx}
\usepackage{grffile}
\usepackage{xcolor}
\usepackage[noadjust]{cite} 
\usepackage[colorlinks=true, allcolors=blue]{hyperref}
\newtheorem{lemma}{Lemma}
\newacronym{dd}{DD}{delay-Doppler}
\newacronym{otfs}{OTFS}{orthogonal time frequency space}
\newacronym{idft}{IDFT}{inverse discrete Fourier transform}
\newacronym{dft}{DFT}{discrete Fourier transform}
\newacronym{dt}{DT}{delay-time}
\newacronym{cp}{CP}{cyclic prefix}

\newacronym{2d}{2D}{two dimensional}
\newacronym{dtft}{DTFT}{discrete time Fourier transform}
\newacronym{tf}{TF}{time-frequency}
\newacronym{esprit}{ESPRIT}{estimation of signal parameters via rotational invariance techniques}
\newacronym{los}{LoS}{line of sight}
\newacronym{nlos}{NLoS}{non line of sight}
\newacronym{isfft}{ISFFT}{inverse symplectic finite Fourier transform}
\newacronym{sfft}{SFFT}{symplectic finite Fourier transform}
\newacronym{fft}{FFT}{fast Fourier transform}
\newacronym{ifft}{IFFT}{inverse fast Fourier transform}
\newacronym{1g}{1G}{first generation}
\newacronym{4g}{4G}{fourth generation}
\newacronym{5g}{5G}{fifth generation}
\newacronym{6g}{6G}{sixth generation}
\newacronym{ckm}{CKM}{channel knowledge map}
\newacronym{aod}{AoD}{angle of departure}
\newacronym{mse}{MSE}{mean square error}
\newacronym{ep}{EP}{embedded pilot}
\newacronym{bs}{BS}{base station}
\newacronym{fl}{FL}{federated learning}
\newacronym{cds}{CDS}{cyclic difference set}
\newacronym{csi}{CSI}{channel state information}
\newacronym{uav}{UAV}{unmanned aerial vehicle}
\newacronym{mmimo}{mMIMO}{massive multiple-input multiple-output}
\newacronym{mmwave}{mmWave}{millimeter-wave}
\newacronym{ofdm}{OFDM}{orthogonal frequency-division multiplexing}
\newacronym{imi}{IMI}{identical multi-set intersection}
\newacronym{isi}{ISI}{inter-symbol interference}
\newacronym{cs}{CS}{compressed sensing}
\newacronym{siso}{SISO}{single-input-single-output}
\newacronym{iai}{IAI}{inter-antenna interference}
\newacronym{ici}{ICI}{inter-carrier interference}
\newacronym{rf}{RF}{radio frequency}
\newacronym{fr2}{FR2}{frequency range 2}
\newacronym{fr1}{FR1}{frequency range 1}
\newacronym{3gpp}{3GPP}{3rd Generation Partnership Project}
\newacronym{ompfr}{OMPFR}{orthogonal matching pursuit with fractional
	refinement}
\newacronym{ss}{SS}{spatially spread}
\newacronym{doa}{DoA}{direction of arrival}
\newacronym{dda}{DDA}{delay, Doppler, and angular}
\newacronym{3d}{3D}{three dimensional}
\newacronym{pgm}{PGM}{proximal gradient descent}
\newacronym{ls}{LS}{least squares}
\newacronym{lms}{LMS}{least mean square}
\newacronym{kf}{KF}{Kalman filter}
\newacronym{ekf}{EKF}{extended Kalman filter}
\newacronym{bem}{BEM}{basis expansion model}
\newacronym{ser}{SER}{symbols error rate}
\newacronym{ukf}{UKF}{unscented Kalman filter}
\newacronym{crlb}{CRLB}{Cramer-Rao lower bound}
\newacronym{vkf}{VKF}{vector Kalman filter}
\newacronym{scm}{SCM}{spatial
	channel model}
\newacronym{cir}{CIR}{channel impulse response}
\newacronym{satc}{SATC}{spatial average of temporal correlation}
\newacronym{ar}{AR}{autoregressive}
\newacronym{mlp}{MLP}{multi-layer perceptron}
\newacronym{lmmse}{LMMSE}{linear minimum mean square error}
\newacronym{gdss}{GDSS}{gabor division spread spectrum}
\newacronym{rmse}{RMSE}{root mean square error}
\newacronym{zblp}{ZBLP}{zero-bin low-PAPR}
\newacronym{papr}{PAPR}{peak-to-average-power ratio}
\newacronym{zpotfs}{ZP-OTFS}{zero-pad OTFS}
\newacronym{rv}{RV}{range-velocity}
\newacronym{ftst}{FTST}{fast-time-slow-time}

\newacronym{idi}{IDI}{inter-Doppler interference}
\newacronym{iddi}{IDDI}{inter-delay-Doppler interference}
\newacronym{vrcf}{VRCF}{variable resolution coarse-to-fine}
\newacronym{isac}{ISAC}{integrated sensing and communication}
\newacronym{mlmfs}{ML-MFS}{maximum likelihood based on multi-frame superposition}
\newacronym{woamfs}{WOA-MFS}{whale optimization multi-frame superposition}
\newacronym{ml}{ML}{maximum likelihood}
\newacronym{am}{A\&M}{Aboutanios and Mulgrew}
\newacronym{haqse}{HAQSE}{hybrid A\&M and q-shift estimator}
\newacronym{cfh}{CFH}{coarse-to-fine HAQSE}
\newacronym{music}{MUSIC}{Multiple Signal Classification}
\newacronym{snr}{SNR}{signal-to-noise ratio}
\newacronym{oddm}{ODDM}{orthogonal delay-Doppler division Multiplexing}
\newacronym{sbl}{SBL}{sparse Bayesian learning}
\newacronym{grasbi}{GRASBI}{grid refinement and adjustment-based sparse Bayesian inference}
\newacronym{tgraesbi}{T-GRAESBI}{grid refinement and adjustment-based sparse Bayesian inference with Student's t distribution}
\newacronym{ogsbi}{OGSBI}{off-grid sparse Bayesian inference}

\newacronym{gesbi}{GESBI}{grid evolution-based sparse Bayesian inference}
\newacronym{tgeesbi}{T-GEESBI}{grid evolution-based efficient sparse Bayesian inference with Student's t distribution}
\newacronym{1d}{1D}{one-dimensional}
\newacronym{qse}{QSE}{$q$-shift estimator}
\newacronym{mqse}{mQSE}{modified 
	\gls{qse}}
\newacronym{io}{I/O}{input-output}

\newacronym{omp}{OMP}{orthogonal matching pursuit}
\newacronym{somp}{SOMP}{structured OMP}
\newacronym{kd}{$K$D}{$K$-dimensional}
\newacronym{embb}{eMBB}{enhanced mobile broadband}
\newacronym{urllc}{URLLC}{ultra-reliable low-latency communications}
\newacronym{mmtc}{mMTC}{massive machine-type communications}

\newacronym{fembb}{feMBB}{further enhanced mobile broadband}
\newacronym{eurllc}{eURLLC}{enhanced ultra-reliable low-latency communications}
\newacronym{ummtc}{umMTC}{ultra-massive machine-type communications}
\newacronym{mimo}{MIMO}{multiple-input multiple-output}

\newacronym{ldhmc}{LDHMC}{long-distance and high-mobility communications}
\newacronym{elpc}{eLPC}{enhanced low-power communications}

\newacronym{tdma}{TDMA}{time division multiple access}
\newacronym{fdma}{FDMA}{frequency division multiple access}
\newacronym{cdma}{CDMA}{code division multiple access}

\newacronym{ber}{BER}{bit error rate}
\newacronym{awgn}{AWGN}{additive white Gaussian noise}
\newacronym{ma}{MA}{multiple access}
\newacronym{2g}{2G}{second generation}
\newacronym{3g}{3G}{third generation}
\newacronym{sms}{SMS}{short message service}
\newacronym{ofdma}{OFDMA}{orthogonal frequency division multiple access}
\newacronym{scfdma}{SC-FDMA}{single-carrier frequency division multiple access}
\newacronym{fbmc}{FBMC}{filter bank multicarrier}
\newacronym{oob}{OOB}{out-of-band}
\newacronym{fofdm}{f-OFDM}{filtered OFDM}
\newacronym{oma}{OMA}{orthogonal multiple access}
\newacronym{noma}{NOMA}{non-orthogonal multiple access}
\newacronym{qam}{QAM}{quadrature amplitude modulation}
\newacronym{dmt}{DMT}{discrete  multitone}
\newacronym{mu}{MU}{multi-user}
\newacronym{bd}{BD}{block diagonalization}
\newacronym{zak}{ZAK}{Zak}
\newacronym{dzt}{DZT}{discrete Zak transform}
\newacronym{idzt}{IDZT}{inverse discrete Zak transform}
\newacronym{rcpotfs}{RCP-OTFS}{reduced cyclic-prefix OTFS}
\newacronym{rzpotfs}{RZP-OTFS}{reduced zero-pad OTFS}
\newacronym{cpotfs}{CP-OTFS}{cyclic-prefix OTFS}
\newacronym{dtzt}{DTZT}{discrete time Zak transform}
\newacronym{fde}{FDE}{frequency domain equalization}
\newacronym{mrc}{MRC}{maximum ratio combining}
\newacronym{map}{MAP}{maximum a posteriori}
\newacronym{zf}{ZF}{zero forcing}
\newacronym{zdf}{ZC}{Zadoff-Chu}
\newacronym{gsvd}{GSVD}{generalized singular value decomposition}
\newacronym{dfe}{DFE}{decision feedback equalizer}
\newacronym{mp}{MP}{message passing}
\newacronym{oamp}{OAMP}{orthogonal approximate message passing}
\newacronym{gmp}{GMP}{gaussian message passing}
\newacronym{pcp}{PCP}{pilot with CP}
\newacronym{mamp}{MAMP}{memory approximate message passing}
\newacronym{nmse}{NMSE}{normalized mean square error}
\newacronym{las}{LAS}{likelihood ascent search}
\newacronym{mmse}{MMSE}{minimum mean square error}
\newacronym{sip}{SIP}{superimposed pilot}
\newacronym{sp}{SP}{spreaded pilot}
\newacronym{ldpc}{LDPC}{low-density parity-check}
\newacronym{epicce}{EPICCE}{message passing (expectation propagation)-based interference canceling channel estimation}
\newacronym{ul}{UL}{uplink}
\newacronym{dl}{DL}{downlink}
\newacronym{vbl-somp}{VBL-SOMP}{variable block length-simultaneous orthogonal matching pursuit}
\newacronym{sbee}{SBEE}{smoothed basis expansion extrapolation}
\newacronym{v2i}{V2I}{vehicle-to-infrastructure}
\newacronym{rsu}{RSU}{ roadside unit}
\newacronym{ula}{ULAs}{uniform linear arrays}
\newacronym{sdr}{SDR}{software-defined radio}
\newacronym{zc}{ZC}{Zadoff–Chu}
\newacronym{sinr}{SINR}{signal-to-interference-plus-noise ratio}
\newacronym{egc}{EGC}{equal gain combining}
\newacronym{ccdf}{CCDF}{complementary cumulative distribution function}
\newacronym{p2cp}{P2CP}{pilot with two-dimensional cyclic prefix }
\newacronym{fam}{FAM}{frequency-domain A\&M}
\newacronym{epsbl}{EP-SBL}{}
\newacronym{epst}{EP-ST}{}
\newacronym{np}{NP}{number of pilots}
\newacronym{pp}{PP}{pilot percentage}
\newacronym{prb}{PRB}{physical resource block}
\newacronym{st}{ST}{single tap}

\begin{document}

\title{MIMO-OTFS Channel Estimation as a Frequency Estimation Problem: A Pilot Design with 2D Cyclic Prefix}

\author{Omid Aghda, Michal Szczachor, Dariusz Kania, Robin Shrestha, Mohd Adnan, João Guerreiro, Nuno Souto, Rui Dinis
\thanks{This work was conducted within the MiFuture project, which has received funding from the European Union’s Horizon Europe (HE) Marie
	Skłodowska-Curie Actions MiFuture HORIZON-MSCA2022-DN-01, under Grant Agreement number 101119643. The work was partially supported by Portuguese national funds through FCT – Fundação para a Ciência e a Tecnologia, I.P., and, when eligible, co-funded by EU funds under project/support UID/50008/2025 – Instituto de Telecomunicações, with DOI identifier "https://doi.org/10.54499/UID/50008/2025".}
}

\markboth{Journal of \LaTeX\ Class Files,~Vol.~14, No.~8, August~2021}%
{Shell \MakeLowercase{\textit{et al.}}: A Sample Article Using IEEEtran.cls for IEEE Journals}


\maketitle

\begin{abstract}
	Channel estimation in orthogonal time frequency space (OTFS) modulation has been widely studied. A good trade-off between complexity and performance is still difficult to achieve. Pilot design also plays an important role since it affects how channel estimation algorithms can be applied. In this paper, we propose a pilot with a two-dimensional cyclic prefix (P2CP) for multiple-input multiple-output (MIMO)-OTFS modulation. The proposed pilot enables the use of frequency estimation methods for estimating channels with fractional delay and Doppler. A sequence-based pilot is used to maintain a low peak-to-average power ratio (PAPR) while reducing pilot overhead compared with existing similar approaches. An approximation of the delay and Doppler kernels is introduced to reformulate the channel input-output (I/O) relation as a frequency estimation problem. We then modify the Aboutanios and Mulgrew (A\&M) algorithm to operate directly in the delay-Doppler (DD) domain. Iterative interference cancellation is also applied across the transmit antennas and channel paths to improve the estimation accuracy. Simulation results show that the proposed method achieves lower PAPR and better channel-estimation performance than the considered benchmark methods while requiring substantially less computation than the high-accuracy benchmark. The MATLAB implementation of the proposed method is publicly available. 
\end{abstract}


\section{Introduction}
\Gls{otfs} modulation was introduced in \cite{Hadani7925924} as a candidate waveform for wireless transceivers in high-mobility scenarios. In such environments, Doppler shifts degrade \gls{ofdm} performance by introducing \gls{ici}. High mobility also causes rapid channel variations, which increases the pilot overhead required for channel estimation. \Gls{otfs} addresses this issue by representing the channel in the \gls{dd} domain and using this domain to transmit data, where the channel response remains approximately invariant over a longer duration than in the frequency domain. A large body of work has investigated \gls{otfs} in the context of channel estimation, data detection, and beamforming. This paper focuses on channel estimation.

A major challenge in \gls{otfs} arises because signal processing for channel estimation and data detection is performed in the digital domain, where the delay and Doppler values of each wireless path may not align with integer sampling points. This misalignment, known as fractional delay and Doppler, distorts the perceived \gls{csi} and degrades the \gls{dd} channel sparsity~\cite{Guocheng11145903}, which in turn affects symbol detection performance.
Existing channel estimation methods handle this issue in different ways. One class of methods estimates a virtual-tap-based channel representation by modeling the sampled \gls{dd} channel as a collection of integer-grid taps and recovering the corresponding coefficients~\cite{Raviteja8671740,Shen8727425,Zhao9184852}. Various estimation techniques have been employed for this purpose, including threshold-based \gls{st} estimation \cite{Raviteja8671740, Kollengode8647394}, greedy sparse recovery algorithms \cite{Shen8727425, AbbassiAghda2025OTFS}, and \gls{sbl} method \cite{Zhao9184852}. However, these approaches neglect that the observed coefficients generally arise from the spreading of physical propagation paths with fractional delay and Doppler values. As a result, the estimated taps do not correspond directly to the physical channel parameters. Instead, they represent the channel on the sampled \gls{dd} grid. This can degrade channel equalization and data detection performance~\cite{AbbassiAghda2025OTFS}. Alternatively, other methods seek to estimate the non-sampled, continuous-valued physical channel parameters. These parameters include the path delays, Doppler shifts, and channel gains. Different techniques have also been proposed for this task, including interpolation-based refinement methods \cite{Jitsumatsu10920676, Zhang10279816} and \gls{sbl}-based approaches~\cite{Wei_OGSBI_9738478,Shan10857972,Shan_Gesbi_10283794}. For example, the method in~\cite{Wei_OGSBI_9738478} employs a dense virtual grid to first approximate the channel in the \gls{dd} domain, followed by a refinement stage based on \gls{sbl} to recover the fractional parameters by updating hyperparameters. While such methods alleviate the model mismatch associated with virtual-tap-based representations and generally improve estimation accuracy, they typically incur a significantly higher computational complexity. Therefore, although OTFS channel estimation methods can be categorized according to the underlying estimation algorithm, a fundamental distinction lies in whether they estimate a virtual channel representation or the true physical channel parameters.

Besides the channel estimation algorithm itself, pilot design also plays an important role in \gls{otfs} systems. A widely adopted approach is the \gls{ep} scheme proposed in~\cite{Raviteja8671740}, where a high-power pilot symbol is surrounded by zero-valued guard intervals to avoid interference from data symbols within the same \gls{prb}. Although simple and effective, concentrating the pilot energy in a single resource element results in a high \gls{papr}~\cite{Aghda_journal_10614842}. To alleviate this issue, alternative pilot structures distribute the same total pilot power across multiple \gls{dd} bins, reducing the \gls{papr} while introducing different guard configurations and estimation procedures~\cite{Shen8727425, AbbassiAghda2025OTFS, Aghda_conference_10334727, Wei_OGSBI_9738478, Farhang10279828PCP}.    Importantly, pilot design and channel estimation strategy are largely independent choices. Both embedded-pilot and spread-pilot structures can be combined with either virtual-tap-based estimation or approaches that estimate the true channel parameters. As representative reference schemes considered throughout this paper, the virtual-tap-based estimator of~\cite{Raviteja8671740}, implemented with the embedded-pilot structure proposed therein, is referred to as \gls{epst}. Likewise, the \gls{sbl}-based true-parameter estimator of~\cite{Wei_OGSBI_9738478}, which can be applied with different pilot structures, is referred to as \gls{epsbl}. 

Among the existing spread-pilot designs, the \gls{pcp} scheme proposed in~\cite{Farhang10279828PCP} is particularly relevant to the present work. In this scheme, a \gls{zc}-sequence-based pilot is placed in the \gls{dd} domain, and a \gls{cp} obtained from the pilot sequence is appended to the pilot along the delay dimension. Channel estimation is then performed using a two-stage procedure consisting of a linear estimator followed by an \gls{ls} refinement. By distributing the pilot power across multiple \gls{dd} bins, the scheme achieves a low \gls{papr}. However, its estimator recovers a virtual-tap-based channel representation and does not directly estimate the fractional delays and Doppler shifts of the physical propagation paths.

To extend a pilot design from \gls{siso} to \gls{mimo}-\gls{otfs}, two main approaches can be followed. A separate pilot region can be assigned to each transmit antenna, or the pilots can be superimposed within the same region. Separate allocation avoids inter-antenna pilot interference, as in single-tone pilot designs~\cite{Raviteja8671740,Kollengode8647394}. However, its pilot overhead grows with the number of transmit antennas. Superimposed pilot sequences provide a more overhead-efficient alternative~\cite{Shen8727425,Ding9440710}. In this case, pilot separation is achieved through joint sequence design and iterative interference cancellation. The method in~\cite{Wenbo10476726} adopts an intermediate approach by adjusting the degree of pilot overlap to balance estimation performance and pilot overhead.

To reduce the complexity of fractional delay and Doppler estimation in \gls{otfs}, we showed in~\cite{AbbassiAghda2026AM} that the channel estimation problem can be reformulated as a conventional frequency estimation problem. This allows frequency-estimation algorithms with different accuracy-complexity tradeoffs~\cite{Aboutanios1408177,Serbes20198573879,Dariusz6785974} to be adapted to \gls{otfs} channel estimation. Accordingly, we applied the \gls{2d} \gls{am} algorithm to estimate the true channel parameters. However, the method relied on an \gls{ep} structure, resulting in a high \gls{papr}.
In~\cite{aghda2026orthogonalVTCFALL2026}, we extended this approach to the \gls{mimo} scenario by introducing a sequence-based pilot design. The pilot sequences of different transmit antennas were superimposed within the same pilot frame. The receiver exploited the block-circulant structure of the pilot matrix to separate the pilot sequences of the different transmit antennas through matched filtering. After separation, the matched-filter outputs had the structure required by the \gls{2d} \gls{am} algorithm, allowing the channel parameters associated with each transmit antenna to be estimated separately. This design also reduced the \gls{papr} compared with the \gls{ep} structure. Despite these advantages, several limitations remain. First, the estimation performance deteriorates as the number of transmit antennas or channel paths increases. In both cases, the increased interference in the matched-filter outputs makes it more difficult to estimate the parameters of individual paths.
The method also requires one complete \gls{otfs} frame for pilot transmission and another for data transmission, resulting in a pilot overhead of 50\%. Finally, in both methods, the received signal must be transformed into the \gls{tf} domain because the \gls{2d} \gls{am} estimator operates on a \gls{tf}-domain signal. While the overall complexity remains low, this transformation introduces some additional computational cost. The remaining concerns are therefore the performance degradation as the number of transmit antennas or channel paths increases, the pilot overhead, and the extra processing required by the \gls{tf}-domain transformation.

To address these limitations, we propose a \gls{p2cp} pilot design to estimate the channel in \gls{mimo}-\gls{otfs}, which generalizes the \gls{pcp} scheme in~\cite{Farhang10279828PCP} by adding a \gls{cp} along both the delay and Doppler dimensions. This \gls{2d} extension enables the pilot region \gls{io} model to be expressed using a block-circulant pilot matrix. Matched filtering can then separate the pilot signals associated with different transmit antennas, after which the channel parameters are estimated using the \gls{am} algorithm. To obtain the required estimation structure, we introduce an empirical approximation of the channel kernel after removing the pilot contribution. The proposed design uses only part of the \gls{otfs} frame for pilot transmission, thereby reducing the pilot overhead compared with~\cite{aghda2026orthogonalVTCFALL2026}. Moreover, distributing the pilot power across a sequence avoids the high \gls{papr} of the \gls{ep}-based method in~\cite{AbbassiAghda2026AM}. We also modify the \gls{am} estimator to operate directly in the \gls{dd} domain, removing the need for the \gls{tf}-domain transformation used in our previous methods. The resulting approach estimates the true channel parameters. It achieves better estimation performance than the representative \gls{epst}~\cite{Raviteja8671740} and \gls{epsbl}~\cite{Wei_OGSBI_9738478} schemes and substantially lower complexity than \gls{epsbl}, while \gls{epst} remains computationally simpler.

The main contributions of this work are summarized as follows: 
\begin{itemize} 
	\item The \gls{p2cp} frame structure is proposed to provide a block-circulant pilot matrix for \gls{mimo}-\gls{otfs} channel estimation. Different pilot sequences are supported, while both the pilot overhead and \gls{papr} are reduced.
	\item A channel estimation method for \gls{mimo}-\gls{otfs} is proposed based on an approximation of the \gls{dd}-domain channel kernel. Through this approximation, the channel estimation problem is reformulated as a frequency estimation problem, enabling the use of the \gls{am} algorithm.
	\item The \gls{am} algorithm is modified to operate directly in the \gls{dd} domain. As a result, the additional transformation into the \gls{tf} domain is avoided, and the estimation complexity is reduced.
	\item The estimation accuracy of the methods in~\cite{aghda2026orthogonalVTCFALL2026,AbbassiAghda2026AM} is improved by introducing two iterative interference-cancellation procedures. The contributions of the other transmit antennas are removed through inter-antenna interference cancellation, while those of the other estimated paths are removed through multipath interference cancellation.
\end{itemize} 

The remainder of this paper is organized as follows. Section~II presents the system model and the \gls{mimo}-\gls{otfs} channel \gls{io} relation. Section~III provides the complex-exponential representation of the channel. Section~IV introduces the proposed pilot design and preprocessing, while Section~V presents the channel estimation algorithm.  Section~VI analyzes the computational complexity of the proposed method and its benchmark. Sections~VII and~VIII provide the simulation results and conclusions, respectively. 

The principal notation used throughout this paper is summarized in Table~\ref{tab:notation}.
The MATLAB implementation of the proposed method is publicly available at \href{https://github.com/OmidAghda/OTFS_System_Model}{GitHub repository}.

\begin{table}[t]
	\caption{Notation Summary}
	\label{tab:notation}
	\centering
	\footnotesize
	\renewcommand{\arraystretch}{1.1}
	\begin{tabular}{c p{0.65\columnwidth}}
		\hline
		\textbf{Notation} & \textbf{Description} \\
		\hline
		$\mathbf{A}$, $\mathbf{a}$, $a$
		& Matrix, vector, and scalar, respectively. \\
		
		$\mathbf{a}[l]$
		& $l$-th element of $\mathbf{a}$. \\
		
		$\mathbf{A}[l,k]$
		& $(l,k)$-th element of $\mathbf{A}$ (row $l$, column $k$). \\
		
		$l$, $k$
		& Delay and Doppler indices, respectively; $l=0,\ldots,M-1$ and $k=0,\ldots,N-1$. \\
		
		$l_p$, $k_p$
		& Delay and Doppler indices of pilot sequence, respectively; $l_p=0,\ldots,M_p-1$ and $k_p=0,\ldots,N_p-1$. \\
		
		$\mathbf{A}[:,i]$
		& $i$-th column of $\mathbf{A}$. \\

		$(\cdot)^H$
		& Hermitian (conjugate transpose) operator. \\
		
		$\otimes$, $\odot$
		& Kronecker and Hadamard products, respectively. \\
		
		$\mathbf{F}_N$
		& $N$-point \gls{dft} matrix. \\
		
		$\mathcal{CN}(\mu,\sigma^2)$
		& Complex Gaussian distribution with mean $\mu$ and variance $\sigma^2$. \\
		
		$\mathbf{0}_M$, $\mathbf{I}_M$
		& All-zero vector of size $M$ and $M\times M$ identity matrix, respectively. \\
		
		$\mathbf{a}=\operatorname{vec}(\mathbf{A})$ 
		&Column-wise vectorization of matrix $\mathbf{A}$. \\ 
		
		$\mathbf{A}=\operatorname{vec}^{-1}_{B\times C}(\mathbf{a})$ 
		& Inverse vectorization of $\mathbf{a}$ into a $B\times C$ matrix, performed column-wise. \\
		\hline
	\end{tabular}
\end{table}

\section{System Model}
In \gls{otfs} modulation, information symbols are multiplexed in the \gls{dd} domain. To place this domain in context, it is a representation of the \gls{tf} domain under the \gls{sfft}. This change of representation involves a Fourier transform along the time axis and an inverse Fourier transform along the frequency axis. In the \gls{otfs} transceiver, the \gls{dd} domain is divided into $M$ and $N$ bins along the delay and Doppler axes, respectively. Each bin carries information symbols, pilot symbols, or both (superimposed pilot scheme \cite{Aghda_conference_10334727,Mishra9539066}), depending on the adopted resource allocation and pilot design. The $l$-th delay bin corresponds to a delay of $\tau=\frac{l}{M\Delta f}$. The $k$-th Doppler bin  corresponds to a Doppler shift of $\nu=\frac{k}{NT_s}$. Here, $\Delta f$ denotes the subcarrier spacing in the \gls{tf} domain. The available bandwidth is $B=M\Delta f$, and the frame duration is $T=NT_s$. The parameter $T_s$ denotes the \gls{otfs} subsymbol duration and satisfies $T_s\Delta f=1$. For further background, \cite{DDbook,HadaniBook10770784} discusses the wireless interpretation of the \gls{dd} domain and its relation to the \gls{tf} domain, while \cite{Bolcskei564174,janssen1988zak} develops its signal-processing foundations through the Zak transform.

In this paper, we consider a point-to-point \gls{mimo}-\gls{otfs} system with $N_t$ transmit antennas and $N_r$ receive antennas. We show the transmitted and received signal matrices by $\mathbf{X}_t \in \mathbb{C}^{M \times N}$, for $t=1,\ldots,N_t$, and $\mathbf{Y}_r \in \mathbb{C}^{M \times N}$, for $r=1,\ldots,N_r$, respectively. Their vectorized forms are $\mathbf{x}_t=\operatorname{vec}(\mathbf{X}_t)\in\mathbb{C}^{MN\times1}$ and $\mathbf{y}_r=\operatorname{vec}(\mathbf{Y}_r)\in\mathbb{C}^{MN\times1}$.

The channel is parameterized as follows. Each propagation path is characterized by a pair-dependent delay, Doppler shift, and complex gain. These gains are collected in $\mathbf{h}_{r,t}=[h_{1,r,t},\ldots,h_{Q,r,t}]^T\in\mathbb{C}^{Q\times1}$, where $h_{q,r,t}$ denotes the gain of the $q$-th path between transmit antenna $t$ and receive antenna $r$. The normalized delay and Doppler shift of this path are $l_{q,r,t}=B\tau_{q,r,t}$ and $k_{q,r,t}=T\nu_{q,r,t}$, respectively, where $\tau_{q,r,t}$ and $\nu_{q,r,t}$ denote its physical delay and Doppler shift. These normalized parameters are collected in $\mathbf{l}_{r,t}=[l_{1,r,t},\ldots,l_{Q,r,t}]^T\in\mathbb{R}^{Q\times1}$ and $\mathbf{k}_{r,t}=[k_{1,r,t},\ldots,k_{Q,r,t}]^T\in\mathbb{R}^{Q\times1}$. Each parameter is decomposed into integer and fractional parts as $l_{q,r,t}=l_{q,r,t}^I+l_{q,r,t}^F$ and $k_{q,r,t}=k_{q,r,t}^I+k_{q,r,t}^F$, with $l_{q,r,t}^I\in\mathbb{Z}\cap[0,l_{\max}]$, $k_{q,r,t}^I\in\mathbb{Z}\cap[-k_{\max},k_{\max}]$, and $l_{q,r,t}^F,k_{q,r,t}^F\in[-0.5,0.5]$. Here, $l_{\max}=\tau_{\max}B$ and $k_{\max}=\nu_{\max}T$ denote the maximum normalized delay and Doppler spread, respectively.

With this notation, the \gls{io} equation at the $r$-th received antenna is expressed as \cite{Wei_OGSBI_9738478} 
\begin{equation} 
	\mathbf{y}_r = \sum_{t=1}^{N_t} \mathbf{\Phi}\!\left(\mathbf{l}_{r,t},\mathbf{k}_{r,t}\right) \mathbf{h}_{r,t} + \mathbf{z}_r, 
	\label{eq: sum y_r = Phi * h} 
\end{equation} where $\mathbf{z}_r\in\mathbb{C}^{MN\times1}$ is the \gls{awgn} vector at the $r$-th receive antenna, distributed as $\mathbf{z}_r\sim\mathcal{CN}(\mathbf{0}_{MN},\sigma^2)$.

The role of $\mathbf{\Phi}\!\left(\mathbf{l}_{r,t},\mathbf{k}_{r,t}\right)\in\mathbb{C}^{MN\times Q}$ can be explained through its columns. This matrix depends on $\mathbf{l}_{r,t}$, $\mathbf{k}_{r,t}$, and the transmitted symbol matrix $\mathbf{X}_t$. Its $q$-th column represents the symbol grid shifted according to $l_{q,r,t}$ and $k_{q,r,t}$. Thus,
\begin{equation}
	\mathbf{\Phi}\!\left(\mathbf{l}_{r,t}, \mathbf{k}_{r,t}\right) = \big[\bm{\phi}\!\left(l_{1,r,t}, k_{1,r,t}\right) \;  \cdots \; \bm{\phi}\!\left(l_{Q,r,t}, k_{Q,r,t}\right) \big],
	\label{eq: phi = [phi_1,...,phi_p]}
\end{equation}
where $\bm{\phi}\!\left(l_{q,r,t}, k_{q,r,t}\right) \in \mathbb{C}^{MN \times 1}$ denotes the contribution of the $q$-th propagation path.
The individual elements of $\bm{\phi}\!\left(l_{q,r,t}, k_{q,r,t}\right)$ provide insight into how the transmitted symbol grid is transformed by the delay and Doppler shifts. The $(kM + l)$-th element of $\bm{\phi}\!\left(l_{q,r,t}, k_{q,r,t}\right)$ is given by 
\begin{equation}
	\begin{split}
		\big[\bm{\phi}\!\left(l_{q,r,t}, k_{q,r,t}\right)&\big]_{kM + l}= \; \sum_{k'=0}^{N-1} \sum_{l'=0}^{M-1}
		\mathbf{X}_t[l',k']\\
		&	 \, \zeta_M\!\left( l - l' - l_{q,r,t}\right)\,\zeta_N\!\left(k - k' - k_{q,r,t}\right),
	\end{split}
	\label{eq:phi = sumsum X zeta_M zeta_N}
\end{equation}
where the kernel $\zeta_D(d)=\frac{1}{D}\frac{1-\exp(-j2\pi d)}{1-\exp(-j2\pi d/D)}$ is a periodic function with period $D$ \cite{Wei_OGSBI_9738478}. It should be noted that this kernel arises from the use of rectangular pulse shaping when generating the time-domain signal \cite{Wei_OGSBI_9738478}. 

\subsection{Channel Model Reformulation}
To fully estimate the channel, we need to estimate  $l_{q,r,t}$, $k_{q,r,t}$, and $h_{r,t,i}$. However, the matrix $\mathbf{\Phi}(\mathbf{l}_{r,t},\mathbf{k}_{r,t})$ depends on both $\mathbf{X}_t$ and the channel parameters $\mathbf{l}_{r,t}$ and $\mathbf{k}_{r,t}$. This makes direct channel estimation from \eqref{eq: sum y_r = Phi * h} challenging. In \cite{Wei_OGSBI_9738478}, a first-order Taylor expansion is used to decouple these quantities. The resulting model is linear, but the approximation error degrades estimation performance. In this paper, we use an exact decomposition of each column $\bm{\phi}(l_{q,r,t},k_{q,r,t})$ to write the 2D circular convolution in \eqref{eq:phi = sumsum X zeta_M zeta_N} as
\begin{equation}
	\bm{\phi}\!\left(l_{q,r,t}, k_{q,r,t}\right)
	= \mathbf{X}_{\text{bc},t} \, \mathbf{w}\!\left(l_{q,r,t}, k_{q,r,t}\right),
	\label{eq:Phi = Xw}
\end{equation}
where $\mathbf{X}_{\text{bc},t} \in \mathbb{C}^{MN \times MN}$ is a block-circulant matrix with $N$ blocks, each circulant of size $M \times M$, whose first column is given by $\mathbf{X}_{\text{bc},t}(:,1) =\mathbf{x}_t$. For details on the block-circulant matrix structure, see Appendix~B.5 of \cite{DDbook}. 
The vector $\mathbf{w}(l_{q,r,t},k_{q,r,t})\in\mathbb{C}^{MN\times1}$ contains the products of the kernels $\zeta_M$ and $\zeta_N$ shifted by $l_{q,r,t}$ and $k_{q,r,t}$, respectively. Its entries are given by
\begin{equation}
	\big[\mathbf{w}\!\left(l_{q,r,t}, k_{q,r,t}\right)\big]_{kM+l}
	= \zeta_M\!\left(l - l_{q,r,t}\right)\,\zeta_N\!\left(k - k_{q,r,t}\right).
\end{equation}

Finally, substituting \eqref{eq:Phi = Xw} into \eqref{eq: phi = [phi_1,...,phi_p]} and then using the resulting expression in \eqref{eq: sum y_r = Phi * h}, we rewrite the \gls{io}  equation as
\begin{equation}
	\mathbf{y}_r = \sum_{t=1}^{N_t}\mathbf{X}_{\text{bc},t} \, \mathbf{W}\!\left(\mathbf{l}_{r,t}, \mathbf{k}_{r,t}\right)\mathbf{h}_{r,t} + \mathbf{z}_r 
	\label{eq:reformulated io equation}
\end{equation}
where \begin{equation}
	\scalebox{0.88}
	{$
		\mathbf{W}\!\left(\mathbf{l}_{r,t},\mathbf{k}_{r,t}\right) = \big[\mathbf{w}\!\left(l_{1,r,t}, k_{1,r,t}\right),\cdots,\mathbf{w}\!\left(l_{Q,r,t}, k_{Q,r,t }\right)\big]\in\mathbb{C}^{MN\times Q}.
		$}
\end{equation}

When the fractional delay and Doppler components $l_{q,r,t}^F$ and $k_{q,r,t}^F$ are nonzero, the kernels $\zeta_M(\cdot)$ and $\zeta_N(\cdot)$ spread the energy associated with each transmitted symbol or pilot over neighboring delay and Doppler bins. This effect, commonly referred to as \gls{iddi}, occurs with probability one when the fractional components follow continuous distributions, such as uniform distributions. Consequently, the vectors $\mathbf{w}(l_{q,r,t},k_{q,r,t})$ are no longer sparse, which reduces the sparsity of the channel representation in $\mathbf{W}(\mathbf{l}_{r,t},\mathbf{k}_{r,t})$. This loss of sparsity degrades the channel-estimation performance and, consequently, the subsequent data-detection performance. One approach to preserving sparsity is to reformulate the model as a sparse estimation problem and solve it using \gls{sbl}, as in \cite{Wei_OGSBI_9738478}. However, the use of an oversampled \gls{dd} grid increases the computational complexity, and the resulting improvement in estimation performance may not justify this additional cost.

\section{Channel Representation as a Sum of Complex Sinusoids}
In this section, we show that the channel in \eqref{eq:reformulated io equation} can be represented as a sum of \gls{2d} complex sinusoids, and channel estimation is equivalent to estimating the frequencies and gains of these components. To establish this connection, we first recall a standard inverse Fourier transform identity. 
\begin{lemma}
	\label{lem:dft}
	Let 
	\begin{equation} 
		s[n]=A\exp\left(j2\pi\frac{\alpha}{N}n\right), \,\,\, n=0,\ldots,N-1, 
	\end{equation} 
	where $A\in\mathbb{C}$ is the complex amplitude and $\alpha\in\mathbb{R}$ is the normalized frequency. Its  \gls{dft} is 
	\begin{equation} 
		\begin{split}
			S[k] &=\frac{1}{N}\sum_{n=0}^{N-1}s[n] \exp\left(-j2\pi\frac{kn}{N}\right) \\ &= A\zeta_N(k-\alpha), \qquad k=0,\ldots,N-1. 
		\end{split} 
		\label{eq: dft of complex sinusoidal}
	\end{equation}
\end{lemma}	

The channel model in \eqref{eq:reformulated io equation} contains products of the kernels that appear in \eqref{eq: dft of complex sinusoidal}. One kernel acts along the delay dimension, while the other acts along the Doppler dimension. To apply the identity in Lemma~\ref{lem:dft}, we arrange the effective channel vector $\mathbf{W}(\mathbf{l}_{r,t},\mathbf{k}_{r,t})\mathbf{h}_{r,t}$ as a channel matrix $\mathbf{H}_{r,t}\in\mathbb{C}^{M\times N}$, with $ \operatorname{vec}(\mathbf{H}_{r,t}) =\mathbf{W}(\mathbf{l}_{r,t},\mathbf{k}_{r,t})\mathbf{h}_{r,t}. $ Its entries are 
\begin{equation} 
	\mathbf{H}_{r,t}[l,k] =\sum_{q=1}^{Q}h_{r,t,q} \zeta_M(l-l_{q,r,t})\zeta_N(k-k_{q,r,t}). 
	\label{eq:DD channel}
\end{equation}
From \eqref{eq:DD channel}, the channel matrix is a sum of separable delay- and Doppler-domain kernels. By Lemma~\ref{lem:dft}, these kernels are the inverse \gls{dft}s of complex sinusoids. Hence, the delay and Doppler shifts $(l_{q,r,t},k_{q,r,t})$ play the role of two-dimensional frequencies \cite{Solak9928369}, and $h_{r,t,q}$  as the corresponding complex amplitude. The channel estimation problem now becomes the estimation of the frequencies and amplitudes of a sum of \gls{2d} complex sinusoids. This observation enables the use of classical frequency-estimation techniques. It provides access to a rich literature and advanced algorithms such as \gls{am} \cite{Aboutanios1408177}, \gls{esprit} \cite{Roy32276}, \gls{music}, \gls{qse}, and \gls{haqse}. 

The method, in our previous work \cite{AbbassiAghda2026AM} does not estimate the channel directly from the received \gls{dd} domain signal $\mathbf{y}_r$. Instead, we first transformed $\mathbf{y}_r$ into the \gls{tf} domain and then applied the \gls{2d} \gls{am} estimator to the resulting samples. In contrast, the present work reformulates the \gls{2d} \gls{am} algorithm to estimate the channel directly from $\mathbf{y}_r$, without the need for a transformation into the \gls{tf} domain.

\section{Pilot with Two-
	Dimensional Cyclic Prefix }
In this section, we introduce the proposed \gls{p2cp} structure for the \gls{mimo}-\gls{otfs} system. We then determine the values of the pilot sequence. Based on this design, we reformulate the \gls{io} equation for the samples received in the pilot region and preprocess these samples. The resulting signal is then used for channel estimation at each $r$-th receive antenna.

\subsection{Pilot Design} 
\begin{figure}[!t]
	\centering
	\begin{overpic}[width=2.5in,tics=10]{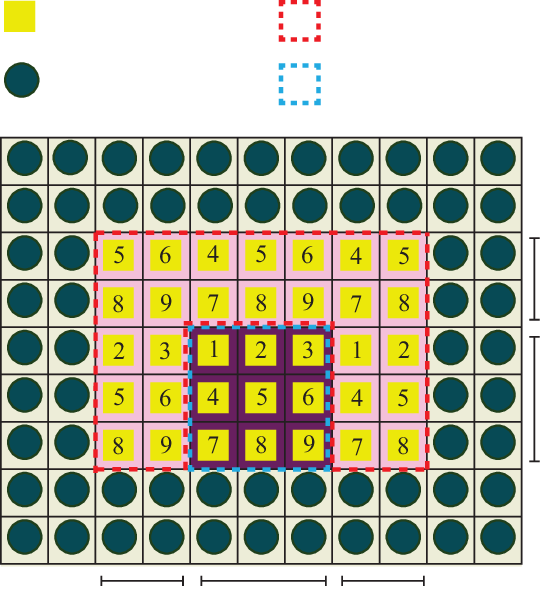}

		\put(-5,72){$0$}
		\put(-5,64){$1$}
		\put(-6,40){$l_0$}
		\put(-13,9){$M$}
		\put(-8,9){$-$}
		\put(-4,9){$1$}

		\put(3,79){$0$}
		\put(11,79){$1$}
		\put(34,79){$k_0$}
		\put(77,79){$N$}
		\put(82,79){$-$}
		\put(86,79){$1$}

		\put(89,52){$M_{cp}$}
		\put(89,33){$M_p$}

		\put(20,0){$N_{cp}$}
		\put(61,-0){$N_{cp}$}
		\put(41.6,-0){$N_p$}
		\put(8,95){Pilot Symbols}
		\put(8,85.5){Data Symbols}
		\put(54,85){Pilot Region}
		\put(54,94.5){Guard Region}
		
	\end{overpic}
	\caption{Proposed P2CP pilot design in the DD domain. The repeated numbers denote copies of the corresponding pilot symbols.}
	\label{fig_1}
\end{figure}

Figure~\ref{fig_1} shows the proposed pilot design. An $M_p \times N_p$ pilot array occupies the dark-purple region, hereafter called the pilot region, with delay indices $\mathcal{L}=\{l_0,\ldots,l_0+M_p-1\}$ and Doppler indices $\mathcal{K}=\{k_0,\ldots,k_0+N_p-1\}$, where $l_0$ and $k_0$ denote the starting indices of the \textit{pilot region}. 
We collect the pilot symbols of the $t$-th transmit antenna in the matrix
$\mathbf{P}_t\in\mathbb{C}^{M_p\times N_p}$, with entries
$\mathbf{P}_t[m,n]=\mathbf{X}_t[l_0+m,\,k_0+n]$, for $m=0,\ldots,M_p-1$ and
$n=0,\ldots,N_p-1$. Its column-wise vectorization is
$\mathbf{p}_t=\operatorname{vec}(\mathbf{P}_t)\in\mathbb{C}^{M_pN_p\times 1}$.
The light-purple \textit{guard regions} contain cyclic extensions of this array, with $M_{cp}$ rows above the pilot region and $N_{cp}$ columns on each side. The repeated numbers, on the pilot symbols in Figure~\ref{fig_1} indicate copies of the corresponding pilot symbols. The remaining regions are used for data multiplexing. At the receiver, we retain only the samples of $\mathbf{y}_r$ indexed by $l\in\mathcal{L}$ and $k\in\mathcal{K}$ for channel estimation. Within the pilot region, \eqref{eq:reformulated io equation}
becomes
\begin{equation}
	\mathbf{y}_{r,\mathrm{P}} = \sum_{t=1}^{N_t}\mathbf{X}_{t,\text{P}} \, \mathbf{W}\!\left(\mathbf{l}_{r,t}, \mathbf{k}_{r,t}\right)\mathbf{h}_{r,t} + \mathbf{z}_{r,\text{P}} \in \mathbb{C}^{M_pN_p\times 1}
	\label{eq:reformulated io equation_reduced}
\end{equation}
Here, the subscript P denotes restriction to the pilot region. The matrix $\mathbf{X}_{t,\mathrm{P}}\in\mathbb{C}^{M_pN_p\times MN}$ contains the rows of $\mathbf{X}_{\mathrm{bc},t}$ indexed by $l\in\mathcal{L}$ and $k\in\mathcal{K}$. We omit the subscript $\mathrm{bc}$ because the resulting matrix is no longer block circulant. The resulting system is underdetermined and difficult to solve directly. 

Some works recast the estimation task as a sparse recovery problem \cite{Wei_OGSBI_9738478, Aghda_journal_10614842}. This increases both the complexity and the problem dimension. We instead seek a lower-complexity method that still offers good performance, considering possible practical implementation in future 6G systems. Our recent estimator in \cite{aghda2026orthogonalVTCFALL2026} employs an \gls{am} algorithm and relies on the pilot matrix in \eqref{eq:reformulated io equation_reduced} to be block-circulant; however, $\mathbf{X}_{t,\mathrm{P}}$ is not. To enable the application of the estimator from \cite{aghda2026orthogonalVTCFALL2026}, we approximate $\mathbf{X}_{t,\mathrm{P}}$ by a block-circulant matrix. The resulting formulation is given by
\begin{equation}
	\mathbf{y}_{r,\mathrm{P}} = \sum_{t=1}^{N_t}\mathbf{\tilde{X}}_{\text{bc},t} \, \mathbf{\tilde{W}}\!\left(\mathbf{l}_{r,t}, \mathbf{k}_{r,t}\right)\mathbf{h}_{r,t} + \mathbf{e}_{r}+  \mathbf{z}_{r,\text{P}}  \in \mathbb{C}^{M_pN_p\times 1},
	\label{eq:reformulated io equation_reduced_apprx}
\end{equation}
where $\mathbf{e}_{r}\in\mathbb{C}^{M_pN_p\times 1}$ is the error introduced by this approximation. The matrix $\mathbf{\tilde{X}}_{\mathrm{bc},t}\in\mathbb{C}^{M_pN_p\times M_pN_p}$ is obtained from $\mathbf{X}_{t,\mathrm{P}}$ by retaining only the columns indexed by $l\in\mathcal{L}$ and $k\in\mathcal{K}$. It consists of $N_p$ circulant blocks of size $M_p\times M_p$, with first column $\mathbf{p}_t=\mathbf{\tilde{X}}_{\mathrm{bc},t}(:,1) $. An exact block-circulant structure requires $M_{cp}= M_p-1$ and $N_{cp}=N_p-1$, which leads to a relatively large pilot overhead.  We further approximate $\mathbf{\tilde{W}}\in\mathbb{C}^{M_pN_p\times Q}$ as
\begin{equation}
	\mathbf{\tilde{W}}\!\left(\mathbf{l}_{r,t}, \mathbf{k}_{r,t}\right) \simeq  \big[\mathbf{\tilde{w}}\!\left(l_{1,r,t}, k_{1,r,t}\right),\cdots,\mathbf{\tilde{w}}\!\left(l_{Q,r,t}, k_{Q,r,t}\right)\big]
	\label{eq:apprx W}
\end{equation}
where 
\begin{equation}
	\scalebox{0.9}{	$\big[\mathbf{\tilde{w}}\!\left(l_{q,r,t}, k_{q,r,t}\right)\big]_{k_pM_p+l_p}
		= \zeta_{M_p}\!\left(l_p - l_{q,r,t}\right)\,\zeta_{N_p}\!\left(k_p - k_{q,r,t}\right).$}
\end{equation}
The effectiveness of the proposed estimator despite the approximation in \eqref{eq:apprx W} is demonstrated through the simulation results.

\subsection{Pilot Values}
To construct the pilot region values $\mathbf{p}_t$, we start by designing $\mathbf{\tilde{X}}_{\mathrm{bc},t}$. We then exploit the eigendecomposition of this block-circulant matrix with circulant blocks.
\begin{lemma}
	\label{lem:bc_eig}
	A square block-circulant matrix $\mathbf{A}$ of size $MN \times MN$, consisting of $N$ blocks of size $M \times M$, where each block is circulant, can be diagonalized via eigen-decomposition as
	\begin{equation}
		\mathbf{A} = (\mathbf{F}_N \otimes \mathbf{F}_M)^{H} \, \mathrm{diag}(\boldsymbol{\lambda}) \, (\mathbf{F}_N \otimes \mathbf{F}_M),
	\end{equation}
	where $\boldsymbol{\lambda}\in\mathbb{C}^{MN\times1}$ contains the eigenvalues of $\mathbf{A}$~\cite{combescure2009block}.
\end{lemma}

Based on Lemma~\ref{lem:bc_eig}, we define 
\begin{equation}
	\mathbf{\tilde{X}}_{\text{bc},t} = \sqrt{M_pN_p}\,
	(\mathbf{F}_{N_p}\otimes\mathbf{F}_{M_p})^{H}\,
	\mathrm{diag}(\mathbf{s}_t)\,
	(\mathbf{F}_{N_p}\otimes\mathbf{F}_{M_p}),
	\label{eq:Xbc_P construction}
\end{equation}
where $\mathbf{s}_t\in\mathbb{C}^{M_pN_p\times 1}$ is the \gls{zc} sequence
assigned to the $t$-th transmit antenna~\cite{3gpp_ts36211_v16}. We
use the \gls{zc} sequence, which is widely adopted in 5G due
to its favorable correlation properties.
Recall that every element of a \gls{zc} sequence has unit magnitude, i.e., $\lvert \mathbf{s}_t[i]\rvert=1$ for $i=0,\ldots,M_pN_p-1$. Therefore, ${\mathbf{\tilde{X}}}_{\mathrm{bc},t}$ is a scaled unitary matrix. That is, ${\mathbf{\tilde{X}}}_{\mathrm{bc},t}^{H} {\mathbf{\tilde{X}}}_{\mathrm{bc},t} = M_pN_p\mathbf{I}_{M_pN_p}$.
In \eqref{eq:Xbc_P construction}, the scaling factor $\sqrt{M_pN_p}$ is introduced to ensure that the transmitted signal has unit power, i.e., $\mathbb{E}\left\lbrace|\mathbf{X}_t[l,k]|^2\right\rbrace=1$. Therefore, we can define the pilot values as
\begin{equation}
	\mathbf{p}_t = \mathbf{\tilde{X}}_{\text{bc},t}(:,1)
	= (\mathbf{F}_{N_p}\otimes\mathbf{F}_{M_p})^{H}\mathbf{s}_t .
	\label{eq:pilot vector}
\end{equation}

The guard regions are then filled
with their cyclic extensions, as shown in Fig.~\ref{fig_1}. 	Considering that $N_t < M_pN_p$, which is a practical assumption, distinct ZC sequences with different root indices can be assigned to the transmit antennas.

\subsection{Matched-Filter Preprocessing}
To estimate the channel between the $t$-th transmit antenna and the $r$-th receive antenna, we apply the pilot-matched filter $\mathbf{\tilde{X}}_{\text{bc},t}^H $ to the received signal $\mathbf{y}_{r,\mathrm{P}}$, as defined in \eqref{eq:reformulated io equation_reduced_apprx}. Using $\mathbf{\tilde{X}}_{\text{bc},t} ^H\mathbf{\tilde{X}}_{\text{bc},t} =M_pN_p\mathbf{I}_{M_pN_p}$, we obtain
\begin{equation} 
	\begin{split} 
		\mathbf{\tilde{y}}_{r,t}&=\mathbf{\tilde{X}}_{\text{bc},t}^{H}\,\mathbf{y}_{r,\mathrm{P}} ={} M_pN_p\mathbf{\tilde{W}}\!\left( \mathbf{l}_{r,t},\mathbf{k}_{r,t}\right)\mathbf{h}_{r,t}  \\ +& \sqrt{M_pN_p}\sum_{\substack{t'=1\\t'\ne t}}^{N_t} \mathbf{\tilde{X}}_{\text{bc},tt'} \mathbf{\tilde{W}}\!\left(\mathbf{l}_{r,t'},\mathbf{k}_{r,t'}\right) \mathbf{h}_{r,t'} +\mathbf{\tilde{X}}_{\text{bc},t} ^H\mathbf{{\bar{z}}}_{r,\text{P}}\\ = &{} M_pN_p\mathbf{\tilde{W}}\!\left( \mathbf{l}_{r,t},\mathbf{k}_{r,t}\right)\mathbf{h}_{r,t} + \mathbf{\tilde{z}}_{r,t}. 
	\end{split} 
	\label{eq: Xy = IWh + XXWh + z} 
\end{equation} 
Here, $\mathbf{\bar{z}}_{r,\text{P}}=\mathbf{e}_{r}+\mathbf{z}_{r,\text{P}} \in\mathbb{C}^{M_pN_p\times 1}$. The vector $\mathbf{\tilde{z}}_{r,t}\in\mathbb{C}^{M_pN_p\times1}$ collects the transformed inter-antenna interference, noise, and approximation error. Furthermore, $\sqrt{(M_pN_p)}\mathbf{\tilde{X}}_{\text{bc},tt'}=\mathbf{\tilde{X}}_{\text{bc},t}^{H}\mathbf{\tilde{X}}_{\text{bc},t'} \in\mathbb{C}^{M_pN_p\times M_pN_p}$ is a block-circulant matrix with circulant blocks whose eigenvalue vector is $\mathbf{s}_{tt'}=\mathbf{s}_t^{*}\odot\mathbf{s}_{t'} \in\mathbb{C}^{M_pN_p\times 1}$. The second term in \eqref{eq: Xy = IWh + XXWh + z} represents inter-antenna interference.

Now, reshape the matched-filter output $\mathbf{\tilde{y}}_{r,t}$ into the matrix $\mathbf{\tilde{Y}}_{r,t}\in\mathbb{C}^{M_p\times N_p}$, such that $\mathbf{\tilde{y}}_{r,t}=\operatorname{vec}(\mathbf{\tilde{Y}}_{r,t})$. Then,
\begin{equation} 
	\scalebox{0.760}{
		$\mathbf{\tilde{Y}}_{r,t}[l_p,k_p] = M_pN_p\sum_{q=1}^{Q} h_{r,t,q} \zeta_{M_p}(l_p-l_{q,r,t}) \zeta_{N_p}(k_p-k_{q,r,t}) + \mathbf{\tilde{Z}}_{r,t}[l_p,k_p]. $
	}
	\label{eq: reduced_channel_model for pilot} 
\end{equation} 
where $\mathbf{\tilde{z}}_{r,t} =\operatorname{vec}(\mathbf{\tilde{Z}}_{r,t})$.
Equation~\eqref{eq: reduced_channel_model for pilot} has the form of a \gls{2d} multi-frequency estimation problem. Therefore, the delay ${l}_{\tau,q}$ and ${k}_{\nu,q}$ Doppler parameters can be estimated using methods such as \gls{music}, \gls{esprit}, \gls{am}, and \gls{haqse}.  In this paper, we use a \gls{2d} extension of the \gls{am} method because it can attain the \gls{crlb} with a computational complexity equivalent to that of an \gls{fft} operation~\cite{Aboutanios71786132015}. The original \gls{am} method is formulated for time-domain samples. However, the observations in \eqref{eq: reduced_channel_model for pilot} are already available in the \gls{dd} domain and are characterized by the kernel $\zeta(\cdot)$. We therefore modify the algorithm to operate directly on these samples. This eliminates the \gls{fft}-based processing required in~\cite{Aboutanios71786132015} and avoids the \gls{dd} to \gls{tf} transformation employed in~\cite{aghda2026orthogonalVTCFALL2026}. As a result, the overall computational complexity is further reduced.

\section{Channel Estimation}
In this section, we estimate the channel parameters between the $t$-th transmit antenna and the $r$-th receive antenna. The estimator contains three iterative operations. First, when estimating this channel, the contributions of the previously estimated channels from the other transmit antennas are removed from the received signal. These inter-antenna interference-cancellation iterations are indexed by $g=1,\ldots,G$, where $G$ denotes their total number. Second, multipath interference cancellation is applied. As each propagation path $q$ is estimated, the contributions of the other estimated paths are reconstructed using their latest parameter updates and removed from the received signal. The multipath-refinement iterations are indexed by $j=1,\ldots,J$, where $J$ denotes their total number. The index $q=1,\ldots,Q$ is reserved for the propagation paths. Finally, internal \gls{am} iterations are carried out to refine the parameter estimates. These iterations are indexed by $u=1,\ldots,U$, where $U$ denotes their total number.
The receiver is assumed to know the number of paths $Q$.
When ${Q}$ is unknown, it can be estimated using the method in \cite{Andres11654403}.

\subsection{Iterative Inter-Antenna Interference Cancellation}

Let $\mathbf{\Phi}_{\mathrm{P}}\!\left( {\mathbf{\hat{l}}}_{r,t}, {\mathbf{\hat{k}}}_{r,t} \right)\in\mathbb{C}^{M_pN_p\times Q}$  denote the pilot-only counterpart of $\mathbf{\Phi}(\cdot)$. It is constructed from \eqref{eq:phi = sumsum X zeta_M zeta_N} and \eqref{eq: phi = [phi_1,...,phi_p]} after setting the data symbols in $\mathbf{X}_t$ to zero and retaining only the rows associated with $l\in\mathcal{L}$ and $k\in\mathcal{K}$. Thus, it contains the contributions of the pilot array and its cyclic extensions within the pilot region.
The vectors ${\mathbf{\hat{l}}}_{r,t}=[\hat{l}_{1,r,t},\ldots,\hat{l}_{Q,r,t}]^T\in\mathbb{R}^{Q\times1}$ and ${\mathbf{\hat{k}}}_{r,t}=[\hat{k}_{1,r,t},\ldots,\hat{k}_{Q,r,t}]^T\in\mathbb{R}^{Q\times1}$ denote the current estimates of the channel delay and Doppler parameters, respectively.
At the $g$-th inter-antenna iteration, the pilot-region residual associated with the $t$-th transmit antenna and the $r$-th receive antenna is
\begin{equation}
	\begin{split}
		\mathbf{v}_{r,t}^{g}
		=
		\mathbf{y}_{r,\mathrm{P}}
		-
		\sum_{\substack{t'=1\\t'\neq t}}^{N_t}
		\mathbf{\Phi}_{\mathrm{P}}\!\left( {\mathbf{\hat{l}}}_{r,t'}, {\mathbf{\hat{k}}}_{r,t'} \right)
		{\mathbf{\hat{h}}}_{r,t'} \in\mathbb{C}^{M_pN_p\times 1}
	\end{split}
	\label{eq:antenna_residual}
\end{equation}

Here, $\hat{\mathbf{h}}_{r,t'} = [\hat{h}_{1,r,t'},\ldots,\hat{h}_{Q,r,t'}]^T \in\mathbb{C}^{Q\times1}$ is the current estimate of the channel gains between transmit antenna $t'$ and receive antenna $r$.
Before the first inter-antenna iteration, all path estimates are initialized to zero. They are subsequently updated
in place while the transmit antennas are processed in the order
$t=1,\ldots,N_t$. Thus, the most recently available estimates are used
in \eqref{eq:antenna_residual}, corresponding to Gauss-Seidel
interference cancellation \cite{saad2003iterative}.

The  matched-filter output is then
\begin{equation}
	\mathbf{y}_{r,t}^{g}
	=
	{\mathbf{\tilde{X}}}_{\mathrm{bc},t}^{H}
	\mathbf{v}_{r,t}^{g}
	\in\mathbb{C}^{M_pN_p\times 1}.
	\label{eq:matched_filter_observation}
\end{equation}
Its matrix form is given by $\mathbf{Y}_{r,t}^{g} = \operatorname{vec}^{-1}_{M_p\times N_p} \!\left(\mathbf{y}_{r,t}^{g}\right)$. For the first iteration ($g=1$) while estimating the channel between receiver and the first transmit antenna ($t=1$), $\mathbf{v}_{r,t}^{g}$ reduces to the received pilot-region observation $\mathbf{y}_{r,\mathrm{P}}$. As  a result, \eqref{eq:matched_filter_observation} reduces to \eqref{eq: Xy = IWh + XXWh + z} which allows the use of \gls{am} algorithm.

\begin{algorithm}[t]
	\caption{Iterative MIMO Channel Estimation}
	\label{alg:channel_estimation}
	\begin{algorithmic}[1]
		\Require Pilot-region observation $\mathbf{y}_{r,\mathrm{P}}$, pilot matrices $\{{\mathbf{\tilde{X}}}_{\mathrm{bc},t}\}_{t=1}^{N_t}$, number of paths $Q$, and iteration numbers $G$, $J$, and $U$.
		\Ensure Channel parameter estimates $\{{\mathbf{\hat{l}}}_{r,t}, {\mathbf{\hat{k}}}_{r,t}, {\mathbf{\hat{h}}}_{r,t}\}_{t=1}^{N_t}$
		\State Initialize all channel parameter estimates to zero
		\For{$g=1,\ldots,G$}
		\For{$t=1,\ldots,N_t$}
		\State Compute the inter-antenna residual $\mathbf{v}_{r,t}^{g}$ using \eqref{eq:antenna_residual}
		\State Compute the matched-filter output $\mathbf{y}_{r,t}^{g}$ using \eqref{eq:matched_filter_observation}
		\For{$j=1,\ldots,J$}
		\For{$q=1,\ldots,Q$}
		\State Compute the path residual $\mathbf{y}_{r,t}^{q,j}$ using \eqref{eq:path_residual}
		\State Estimate the integer delay and Doppler ${\hat{l}}_{q,r,t}^{I}$ and ${\hat{k}}_{q,r,t}^{I}$ using \eqref{eq:integer_peak}--\eqref{eq:signed_integer_doppler}
		\State Refine the delay and Doppler estimates using Algorithm~\ref{alg:am_refinement}
		\State Estimate ${\hat{h}}_{q,r,t}$ using \eqref{eq:gain estimation}
		\EndFor
		\EndFor
		\EndFor
		\EndFor
		\Return $\{{\mathbf{\hat{l}}}_{r,t}, {\mathbf{\hat{k}}}_{r,t}, {\mathbf{\hat{h}}}_{r,t}\}_{t=1}^{N_t}$
	\end{algorithmic}
\end{algorithm}
\subsection{Iterative Multipath Estimation}

During refinement iteration $j$, the residual used to update path $q$
at $g$-th inter-antenna iteration is

\begin{equation}
	\begin{split}
		\mathbf{y}_{r,t}^{q,j}
		=
		\mathbf{y}_{r,t}^{g}
		-		
		M_pN_p\mathbf{\tilde{W}}_{-q}\!\left(\mathbf{\hat{l}}_{r,t},\mathbf{\hat{k}}_{r,t}\right) \mathbf{\hat{h}}_{r,t,-q} \in\mathbb{C}^{M_pN_p\times1}
	\end{split}
	\label{eq:path_residual}
\end{equation}
where $\mathbf{\tilde{W}}_{-q}(\mathbf{\hat{l}}_{r,t},\mathbf{\hat{k}}_{r,t}) \in \mathbb{C}^{M_pN_p \times (Q-1)}$ is obtained from $\mathbf{\tilde{W}}(\mathbf{\hat{l}}_{r,t},\mathbf{\hat{k}}_{r,t})$ by removing its $q$-th column, and $\mathbf{\hat{h}}_{r,t,-q}\in\mathbb{C}^{(Q-1)\times 1}$ is obtained from $\mathbf{\hat{h}}_{r,t}$ by removing its $q$-th element.
The channel estimates appearing in \eqref{eq:path_residual} are updated
in place as the paths are processed in the order $q=1,\ldots,Q$.
Consequently, when path $q$ is updated during refinement iteration
$j$, the estimates obtained in the current iteration $j$ are used for
paths $q'<q$, whereas the estimates from iteration $j-1$ are used for
paths $q'>q$. During the first refinement iteration, the unvisited path
gains remain equal to their initial value of zero.

\begin{algorithm}[t]
	\caption{Two-Dimensional A\&M Refinement}
	\label{alg:am_refinement}
	\begin{algorithmic}[1]
		\Require Residual matrix $\mathbf{Y}_{r,t}^{q,j}$, integer estimates ${\hat{l}}_{q,r,t}^{I}$ and ${\hat{k}}_{q,r,t}^{I}$, and number of iterations $U$
		\Ensure Refined estimates ${\hat{l}}_{q,r,t}$ and ${\hat{k}}_{q,r,t}$
		\State Initialize ${\hat{l}}_{q,r,t}^{F,0}=0$ and $\hat{k}_{q,r,t}^{F,0}=0$
		\For{$u=1,\ldots,U$}
		\State Compute the interpolated Doppler components $y_{0.5}^{u}$ and $y_{-0.5}^{u}$ using \eqref{eq:doppler_interpolation}
		\State Update $\hat{k}_{q,r,t}^{F,u}$ using \eqref{eq:fractional_doppler_update}
		\State Apply the same procedure along the delay dimension to update $\hat{l}_{q,r,t}^{F,u}$
		\EndFor
		\State Compute the final estimates
		\[
		\hat{k}_{q,r,t} = \hat{k}_{q,r,t}^{I} + \hat{k}_{q,r,t}^{F,U}, \qquad
		\hat{l}_{q,r,t} = \hat{l}_{q,r,t}^{I} + \hat{l}_{q,r,t}^{F,U}.
		\]
		\Return $\hat{l}_{q,r,t}$ and $\hat{k}_{q,r,t}$
	\end{algorithmic}
\end{algorithm}

\subsection{Parameter Estimation}
In this subsection, we estimate $\hat{h}_{q,r,t}, \hat{l}_{q,r,t}$ and $\hat{k}_{q,r,t}$ from $\mathbf{y}_{r,t}^{q,j}$.

The integer-bin location of path $q$ is estimated from the largest
element of the residual

\begin{equation}
	\left(
	\overline{l}_{q},
	\overline{k}_{q}
	\right)
	=
	\operatorname*{argmax}_{l_p,k_p}
	\left|
	\mathbf{Y}_{r,t}^{q,j}[l_p,k_p]
	\right|.
	\label{eq:integer_peak}
\end{equation}
where  $\mathbf{Y}_{r,t}^{q,j} = \operatorname{vec}^{-1}_{M_p\times N_p} \left(\mathbf{y}_{r,t}^{q,j}\right).$ As delay indices are nonnegative, the integer delay estimate
is
\begin{equation}
	\hat{l}_{q,r,t}^I
	=
	\overline{l}_{q}.
	\label{eq:integer_delay}
\end{equation}
Because the Doppler dimension is represented periodically, its signed integer estimate is
\begin{equation}
	\hat{k}_{q,r,t}^I
	=
	\begin{cases}
		\overline{k}_{q},
		& \overline{k}_{q}
		\leq \left\lfloor N_p/2\right\rfloor,\\[1mm]
		\overline{k}_{q}-N_p,
		& \text{otherwise}.
	\end{cases}
	\label{eq:signed_integer_doppler}
\end{equation}

The reliability of the peak selection in
\eqref{eq:integer_peak} depends on the received \gls{snr} being above the
\gls{ml} breakdown threshold. Below this threshold, noise dominates the estimation process and the received signal no longer contains sufficient information for reliable parameter identification. As a result, the estimator output becomes effectively random  ~\cite{Serbes8977344}.

The fractional-delay and fractional-Doppler estimation procedures are analogous because \eqref{eq: reduced_channel_model for pilot} is symmetric with respect to the delay and Doppler dimensions. Therefore, we present only the fractional-Doppler estimation in detail. The fractional-delay estimate is obtained by applying the same procedure along the delay dimension.
\subsubsection{Fractional Doppler Estimation}

The fractional Doppler estimate is initialized as $\hat{k}_{q,r,t}^{F,0}=0$.
At the $u$-th A\&M iteration, we evaluate the interpolated Doppler
components using
\begin{equation}
	\begin{split}
		y^u_{\alpha} =&  \sum_{k_p=0}^{N_p-1} \mathbf{Y}_{r,t}^{q,j}[\hat{l}_{{q,r,t}}^I, k_p] \\&\zeta_{N_p}(\hat{k}_{{q,r,t}}^I+ \hat{k}_{{q,r,t}}^{F,u-1}+ \alpha - k_p),\quad \alpha = \pm 0.5
	\end{split}
	\label{eq:doppler_interpolation}
\end{equation}
at the two neighboring points $\alpha=\pm 0.5$ around the current Doppler estimate $\hat{k}_{q,r,t}^{I}+\hat{k}_{q,r,t}^{F,u-1}$.
The fractional Doppler estimate is updated according to the A\&M
expression

\begin{equation}
	\begin{split}
		\hat{k}_{{q,r,t}}^{F,u}
		=
		\hat{k}_{{q,r,t}}^{F,u-1}
		+
		\frac{1}{2}
		\Re\left\{
		\frac{
			y_{0.5}^{u}
			+
			y_{-0.5}^{u}
		}{
			y_{0.5}^{u}
			-
			y_{-0.5}^{u}
		}
		\right\}.
	\end{split}
	\label{eq:fractional_doppler_update}
\end{equation}

After $U$ internal iterations, the complete Doppler estimate is 
\begin{equation} 
	\hat{k}_{q,r,t} = \hat{k}_{q,r,t}^{I} + \hat{k}_{q,r,t}^{F,U}. \label{eq:complete_doppler_estimate} 
\end{equation}
Similarly, after $U$ internal iterations, the complete delay estimate is 
\begin{equation} 
	\hat{l}_{q,r,t} = \hat{l}_{q,r,t}^{I} + \hat{l}_{q,r,t}^{F,U}. 
	\label{eq:complete_delay_estimate} 
\end{equation}

\subsubsection{Estimation of Channel Gains}

Now, the estimated gain can be calculated by projecting the matrix $ \mathbf{Y}_{r,t}^{q,j}$ into the estimated delay and Doppler $\hat{l}_{{q,r,t}}$ and $\hat{k}_{{q,r,t}}$.
\begin{equation}
	\begin{split}
		\hat{h}_{q,r,t} &= \frac{1}{M_pN_p} \sum_{l_p=0}^{M_p-1} \sum_{k_p=0}^{N_p-1}\\& \mathbf{Y}_{r,t}^{q,j}[l_p,k_p] \, \zeta_{M_p}(\hat{l}_{q,r,t} - l_p)\,\zeta_{N_p}(\hat{k}_{q,r,t} - k_p).
	\end{split}
	\label{eq:gain estimation}
\end{equation}

The complete MIMO channel-estimation method is summarized in
Algorithm~\ref{alg:channel_estimation}. The A\&M refinement of the
fractional delay and Doppler is given in
Algorithm~\ref{alg:am_refinement}.

\section{Computational Complexity} \label{subsec:complexity} 
The computational complexity is evaluated in terms of complex multiplications for one receive antenna. Let $ L=M_pN_p.$ For each transmit antenna and inter-antenna iteration, computing the inter-antenna residual in \eqref{eq:antenna_residual} requires $ (N_t-1)LQ $ complex multiplications. Computing the matched-filter output in \eqref{eq:matched_filter_observation} requires $ L^2 $ complex multiplications. For each path update, canceling other paths interference  in \eqref{eq:path_residual} requires  $L(Q-1) $ complex multiplications. The delay- and Doppler-domain \gls{am} updates in \eqref{eq:fractional_doppler_update} and its delay-domain counterpart require $ 2U(M_p+N_p) $ complex multiplications. In addition, the channel-gain update in \eqref{eq:gain estimation} requires $ L $ complex multiplications. Therefore, the complexity associated with each path update is $2U(M_p+N_p)+LQ. $ Since the path-update procedure is repeated for $Q$ paths and $J$ iterations, its total complexity is $JQ\Bigl(2U(M_p+N_p)+LQ\Bigr).$ Consequently, the total computational complexity for $N_r$ receive antenna is 
\begin{equation} 
	\begin{split} C_{\mathrm{P2CP}} &= N_rN_tG \Big[ L^2 +(N_t-1)LQ\\ &+JQ\bigl( 2U(M_p+N_p) +LQ  \bigr) \Big]. 
	\end{split}
	\label{eq:total_complexity} 
\end{equation}
From \eqref{eq:total_complexity}, the matched-filter computation in \eqref{eq:matched_filter_observation} contributes a quadratic complexity term of order $\mathcal{O}(L^2)$, which becomes increasingly dominant as $L$ grows. By exploiting the diagonalization property of $\mathbf{\tilde{X}}_{\mathrm{bc},t}$  in Lemma~2, the matched-filter operation can be implemented efficiently using FFT-based processing. Consequently, the complexity of this operation is reduced from $\mathcal{O}(L^2)$ to $\mathcal{O}(L\log_2 L)$, leading to a further reduction in the overall computational complexity. The resulting complexity expression is given by 
\begin{equation}
	\begin{split} 
		C_{\mathrm{P2CP}} &= N_rN_tG \Big[ L\log_2 L +(N_t-1)LQ \\ &\quad + JQ\bigl(2U(M_p+N_p)+LQ\bigr)\Big]. 
	\end{split} 
	\label{eq:total_complexity_reduced} 
\end{equation}

Comparing the computational complexity of the proposed method with that of \gls{epsbl} (for the \gls{siso} case and one iteration, as reported in Table~II of~\cite{Wei_OGSBI_9738478}) and \gls{epst}, whose complexity is $N_tN_rQ$, and using the simulation parameters of Fig.~\ref{fig:nmse_snr_comparison} with $N_t=N_r=4$ and $M=N=32$, the resulting complexities are $C_{\mathrm{EP\text{-}SBL}}=3.4\times10^8$, $C_{\mathrm{EP\text{-}ST}}=64$, and $C_{\mathrm{P2CP}}=4.3\times10^6$. While \gls{epst} has a very low computational complexity, it estimates only the sampled virtual channel and does not provide individual estimates of physical channel parameters such as path gains, delays, and Doppler shifts. By contrast, the proposed method jointly estimates these parameters with substantially lower complexity than \gls{epsbl}. In addition, the proposed method achieves improved estimation performance compared to both \gls{epsbl} and \gls{epst}.

\section{Simulation Results}
The performance of the proposed methods is evaluated through MATLAB-based simulations. The carrier frequency is set to $3\,\text{GHz}$, and a synthetic channel model with $Q = 4$ paths, $l_{\text{max}} = 4$, and $k_{\text{max}} = 3$ is adopted to ensure that there are taps with a distance of less than $1$ along both the delay and Doppler dimensions. The subcarrier spacing is assumed to be $\Delta f = 15\,\mathrm{kHz}$, corresponding to the standardized NR $\mu = 0$ numerology that is widely used in practical FR1 FDD deployments. The average power of the transmitted signal is assumed to be $\mathbb{E}\left\{|\mathbf{X}[l,k]|^2\right\}=1$, and the \gls{snr} is defined as $\mathrm{SNR} = \frac{1}{\sigma^2}$. The maximum velocity in the environment is set to $500\,\text{km/h}$. The NMSE of the channel is defined as $\text{NMSE} = \frac{\left\| \mathbf{H}_{r,t} - {\mathbf{\hat{H}}}_{r,t} \right\|_F^2}{\left\|\mathbf{H}_{r,t} \right\|_F^2}$, where $\mathbf{\hat{H}}\in\mathbb{C}^{M\times N}$ is obtained by substituting the estimated parameters into \eqref{eq:DD channel}. Unless otherwise stated, we consider $M_{cp} = l_{\text{max}}$ and $N_{cp} = k_{\text{max}}$. 
The simulations assume a common set of delay and Doppler parameters for all transmit-receive antenna pairs, while the path gains are generated independently according to a Rayleigh fading model, $h_q \sim \mathcal{CN}(0,1/Q)$, yielding unit average channel power.
As observed in \cite{Aboutanios1408177}, two \gls{am} iterations are generally sufficient. Therefore, $U=2$ is used throughout the simulations.

Our proposed method is labeled as \gls{p2cp}. The method in \cite{Raviteja8671740} is referred to as \gls{epst}, while the method in \cite{Wei_OGSBI_9738478} is labeled as \gls{epsbl}. These two methods are adopted as benchmark schemes for comparison. The \gls{epst} method is a representative virtual-tap-based estimator. It achieves a good balance between estimation performance and computational complexity. For this reason, it is widely used as a benchmark in the \gls{otfs} literature. The \gls{epsbl} method estimates the true physical channel parameters. It is a well-known \gls{sbl}-based estimator and provides high estimation accuracy. However, it has a considerably higher computational complexity. Although several other channel estimation techniques have been reported in the literature, a more comprehensive comparative study is beyond the scope of this work and is left for future investigation. The pilot overhead in each \gls{otfs} symbol is defined as \gls{pp} $ = \frac{\text{number of pilot (\gls{np})}}{MN}\times100$. In our \gls{p2cp}, \gls{np} = $(M_{cp}+M_p)(2N_{cp}+N_p)$, whereas in \gls{epsbl} and \gls{epst}, \gls{np} = $(N_t(l_{\text{max}}+1)+l_{\text{max}})(4k_{\text{max}}+1)$. Unless otherwise stated, $M_{cp}=l_{\mathrm{max}}$ and $N_{cp}=k_{\mathrm{max}}$ are used for the proposed \gls{p2cp} method to reduce the pilot overhead. This configuration deviates from the conditions $M_{cp}=M_p-1$ and $N_{cp}=N_p-1$ required for an exact block-circulant structure of $\mathbf{\tilde{X}}_{\mathrm{bc},t}$. Despite this deviation, the proposed method outperforms the benchmark schemes in the considered simulations. A comparison with the full-CP configuration is also presented. As a practical reference, the PUSCH DM-RS overhead in 5G NR high-speed-train scenarios can reach $\frac{3}{14}\times100 \approx 21.4\%$ of the allocated time-frequency resources when three single-symbol DM-RS occasions and two CDM groups without data are configured \cite{HST3GPP38104}.

\begin{figure}[!t] 
	\centering 
	\includegraphics[width=\linewidth]{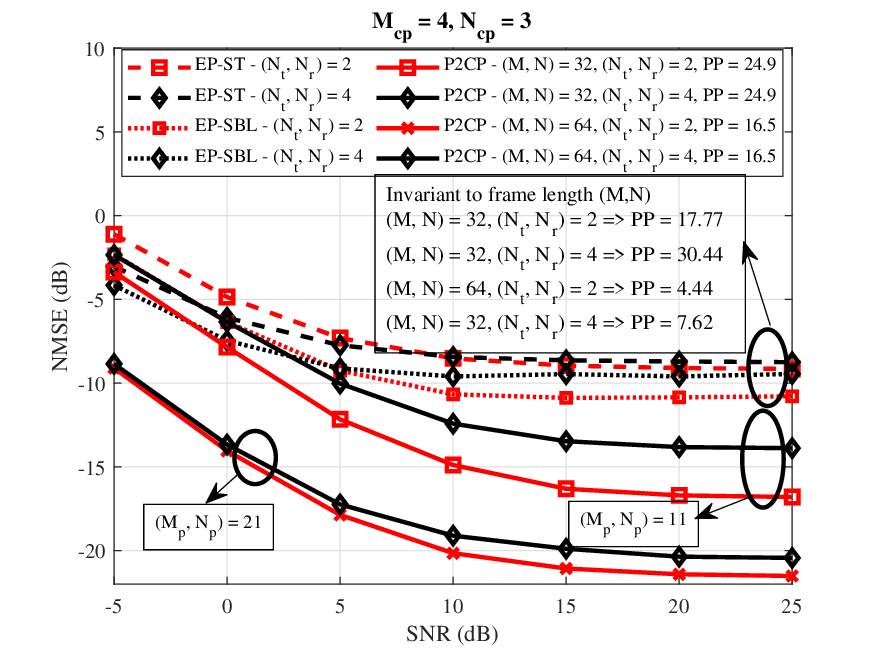} 
	\caption{NMSE of estimated channel versus SNR: Comparison of different methods} 
	\label{fig:nmse_snr_comparison} 
\end{figure}
Figure~\ref{fig:nmse_snr_comparison} compares the channel-estimation \gls{nmse} of the proposed \gls{p2cp} method with those of \gls{epsbl} and \gls{epst}. The performance of the benchmark methods is independent of the frame length because the number of \gls{dd} pilot bins  remains unchanged and the estimation error is normalized. In contrast, \gls{p2cp} benefits from larger values of $M$ and $N$ and outperforms both benchmark methods for the considered frame lengths. At high \gls{snr}s, the gain of \gls{epsbl} over \gls{epst} is only about $1.5$~dB for $N_t=2$ and $0.5$~dB for $N_t=4$. Considering the substantially higher computational complexity of \gls{epsbl}, this relatively small gain may not justify its additional cost. With $(M,N)=64$, \gls{p2cp} provides an improvement of more than $10$~dB over both benchmarks, although at the cost of higher pilot overhead in some configurations. More importantly, for $(M,N)=32$, \gls{p2cp} achieves both lower pilot overhead and better estimation performance as $N_t$ increases. Moreover, unlike the benchmark methods, its pilot overhead does not increase with $N_t$. This makes \gls{p2cp} particularly attractive for systems with shorter frames and a larger number of transmit antennas. However, pilot overhead alone is insufficient to assess the overall system efficiency. Its effect on spectral efficiency should also be considered, which is beyond the scope of this paper.

\begin{figure}[!t] 
	\centering 
	\includegraphics[width=\linewidth]{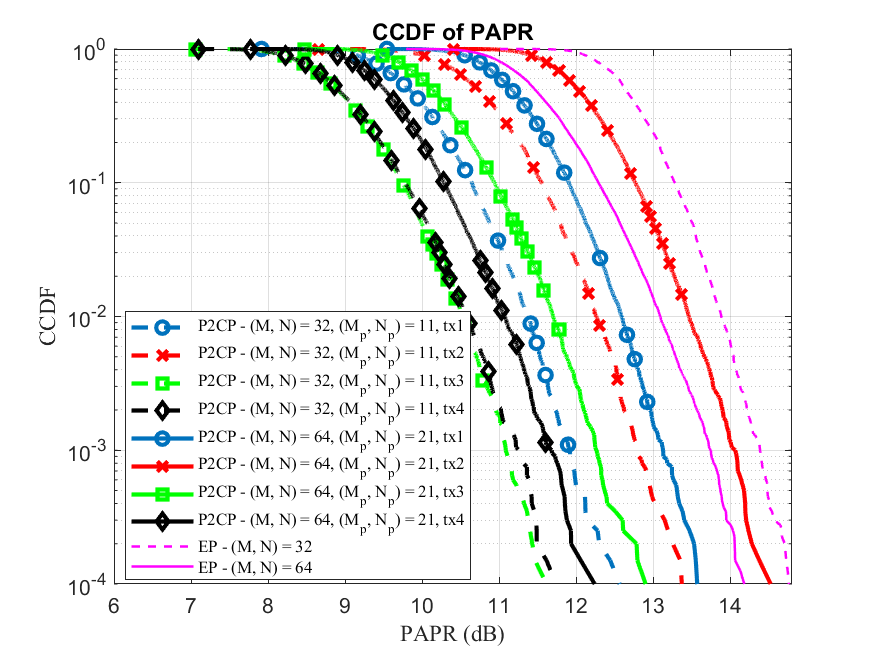} 
	\caption{CCDF of the transmitted signal PAPR for different methods.}
	\label{fig:papr} 
\end{figure}

Figure~\ref{fig:papr} compares the \gls{ccdf} of the \gls{papr} for \gls{p2cp} and the benchmark methods. The \gls{epsbl} and \gls{epst} curves overlap because both methods use the same pilot design; hence, they are represented by a single curve denoted as \gls{ep}. In \gls{p2cp}, each transmit antenna uses a different pilot sequence, resulting in a different \gls{papr} curve. Turning to the numerical results, for $(M,N)=32$ with $(M_p,N_p)=11$, \gls{p2cp} achieves a lower \gls{papr} than \gls{ep} for all transmit antennas, with a maximum reduction of approximately $3.5$~dB at a \gls{ccdf} of $10^{-3}$. For $(M,N)=64$ with $(M_p,N_p)=21$, three of the four transmit antennas achieve a lower \gls{papr}, with a maximum reduction of approximately $2.2$~dB. The remaining antenna has only about $0.2$~dB higher \gls{papr} than \gls{ep}. Overall, these results show that \gls{p2cp} generally reduces the \gls{papr} in addition to improving the channel-estimation performance and reducing computational complexity.

\begin{figure}[!t] 
	\centering 
	\includegraphics[width=\linewidth]{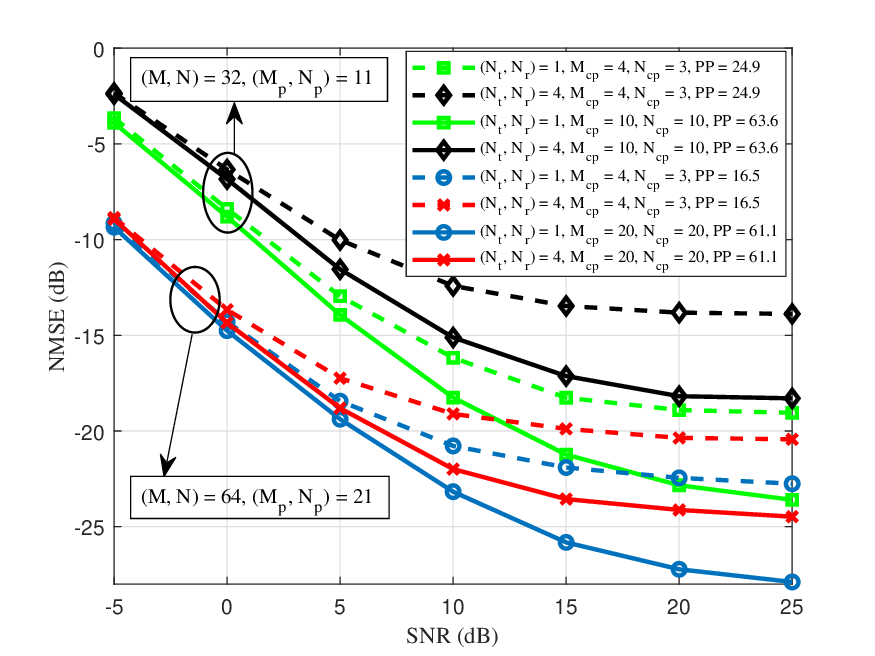} 
	\caption{NMSE  of estimated channel versus SNR: Impact of CP length.} 
	\label{fig:nmse_snr_cp} 
\end{figure} 
Figure~\ref{fig:nmse_snr_cp} illustrates the impact of deviations from the block-circulant structure of $\mathbf{\tilde{X}}_{\mathrm{bc},t}$ on the \gls{nmse} performance of the proposed \gls{p2cp} estimator. For both frame sizes, selecting $M_{cp}<M_p-1$ and $N_{cp}<N_p-1$ results in an approximately 5~dB degradation across the entire \gls{snr} range.  Nevertheless, this performance loss remains moderate, since the proposed method still outperforms \gls{epsbl} and \gls{epst}, as shown in Fig.~\ref{fig:nmse_snr_comparison}. The figure also compares frame sizes $(M,N)=32$ and $(M,N)=64$. The larger frame achieves a lower \gls{nmse} despite using a smaller \gls{pp}$,$ since it contains a larger number of pilot symbols for channel estimation.

\begin{figure}[!t] 
	\centering 
	\includegraphics[width=\linewidth]{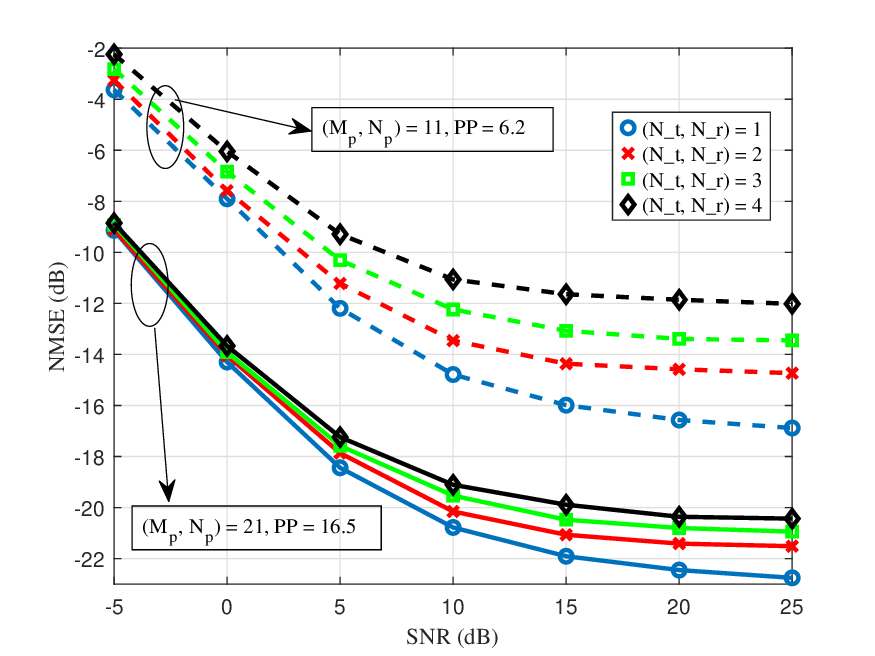} 
	\caption{NMSE of estimated channel versus SNR: Impact of reducing pilot overhead.} 
	\label{fig:nmse_snr_pilot} 
\end{figure} 

Figure~\ref{fig:nmse_snr_pilot} evaluates the impact of pilot overhead on the \gls{nmse} performance of the proposed \gls{p2cp} estimator. Two pilot configurations are considered, namely $(M_p,N_p)=11$ and $(M_p,N_p)=21$, corresponding to pilot percentages of approximately 6.2\% and 16.5\%, respectively. Increasing the pilot overhead by about 10\% yields a significant performance improvement, reducing the \gls{nmse} by roughly 6~dB at low \gls{snr} and up to 8~dB at high \gls{snr}. The figure also shows that the performance degradation associated with increasing the number of transmit antennas becomes less pronounced when more pilot symbols are used. Specifically, increasing $N_t$ from 1 to 4 results in an \gls{nmse} degradation of about 2.5~dB for $(M_p,N_p)=21$, compared with approximately 4.8~dB for $(M_p,N_p)=11$. This suggests that a larger pilot overhead enables more effective suppression of inter-antenna interference.

\begin{figure}[!t] 
	\centering 
	\includegraphics[width=\linewidth]{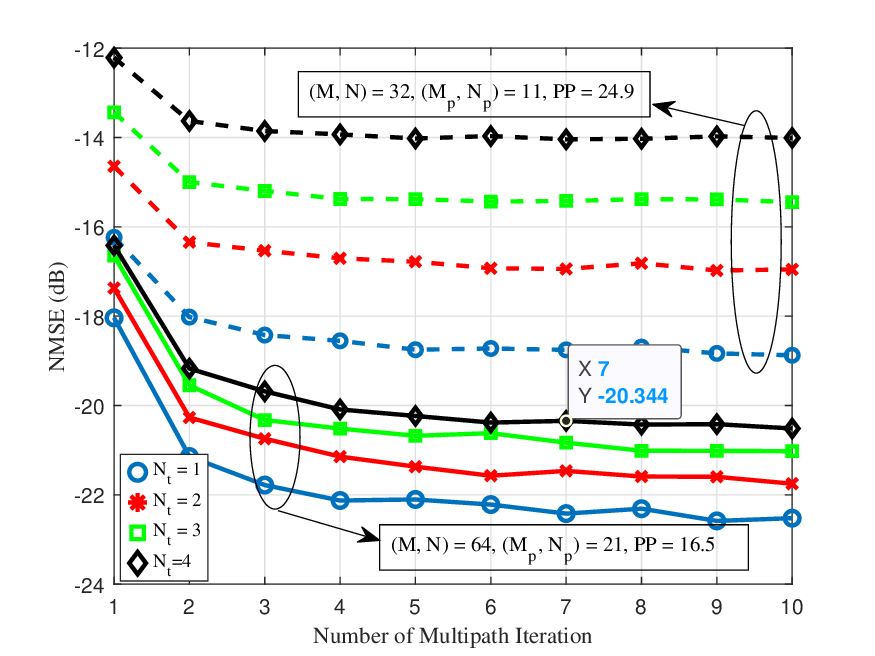} 
	\caption{NMSE of estimated channel versus number of iterations over estimated paths} 
	\label{fig:nmse_am_iter} 
\end{figure} 

We now evaluate the impact of the two iteration parameters in Algorithm~1, namely the multipath refinement iteration number \(J\) and the inter-antenna interference cancellation iteration number \(G\). The effect of \(U\), which controls the internal A\&M frequency estimation procedure in Algorithm~2, is not revisited since it has already been investigated in the original \gls{am} algorithm~\cite{Aboutanios1408177}.

Figure~\ref{fig:nmse_am_iter} shows the \gls{nmse} versus the number of multipath refinement iterations \(J\). Results are presented for two frame sizes, \((M,N)=32\) and \((M,N)=64\), and for \(N_t=1,\ldots,4\). For both frame sizes, increasing \(J\) improves the estimation accuracy. The amount of improvement depends on the number of transmit antennas. For both frame sizes, the gain obtained by increasing \(J\) is larger for \(N_t=4\) than for \(N_t=1\), with an additional improvement of approximately 1~dB. The impact of \(J\) also depends on the frame size. The total \gls{nmse} reduction achieved by increasing \(J\) is nearly twice as large for \((M,N)=64\) as for \((M,N)=32\). The figure also shows that the \gls{nmse} floor is reached with fewer iterations when fewer transmit antennas are employed. For \((M,N)=32\), the curve for \(N_t=1\) reaches its floor at approximately \(J=2\), whereas the curve for \(N_t=4\) continues to improve until approximately \(J=4\). In contrast, for \((M,N)=64\), all considered antenna configurations require approximately \(J=4\) iterations before reaching their minimum \gls{nmse}. This observation leads us to conjecture that the value of \(J\) required for convergence may depend on the number of channel paths \(Q\). However, since only the case \(Q=4\) is considered in this work, a definitive conclusion cannot be drawn.

\begin{figure}[!t] 
	\centering 
	\includegraphics[width=\linewidth]{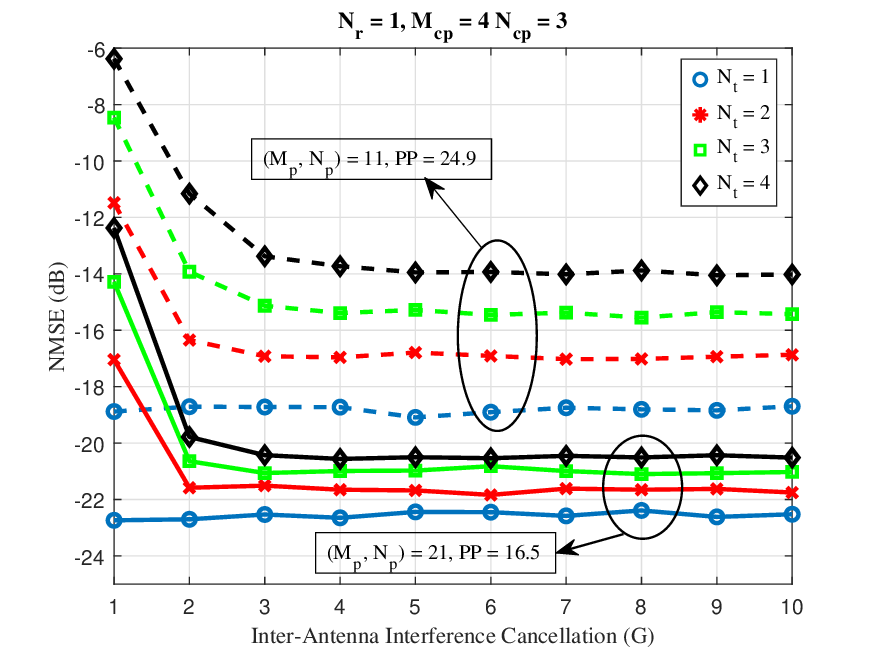} 
	\caption{NMSE  of estimated channel versus number of iterations over antennas.} 
	\label{fig:nmse_iter_antenna} 
\end{figure}

Figure~\ref{fig:nmse_iter_antenna} shows the \gls{nmse} versus the number of inter-antenna interference cancellation iterations \(G\). Results are presented for frame sizes \((M,N)=32\) and \((M,N)=64\), and for \(N_t=1,\ldots,4\). As expected, varying \(G\) has virtually no effect when \(N_t=1\), since no inter-antenna interference is present. For both frame sizes, increasing \(G\) improves the estimation accuracy when multiple transmit antennas are used. The \gls{nmse} reduction becomes larger as \(N_t\) increases, indicating that additional interference cancellation iterations are more beneficial when stronger inter-antenna interference is present. The convergence behavior differs between the two frame sizes. For \((M,N)=64\), nearly all curves reach their minimum \gls{nmse} after approximately \(G=3\) iterations. In contrast, for \((M,N)=32\), the number of iterations required for convergence increases with the number of transmit antennas. Specifically, the \gls{nmse} floor is reached at approximately \(G=3\), \(G=4\), and \(G=5\) for \(N_t=2\), \(N_t=3\), and \(N_t=4\), respectively. It is also worth noting that the total \gls{nmse} improvement achieved by increasing \(G\) from 1 to its convergence value is similar for both frame sizes. The main difference is that the larger frame size reaches its \gls{nmse} floor with fewer interference cancellation iterations.

\section{Conclusion}
In this paper, channel estimation in \gls{mimo}-\gls{otfs} systems was formulated as a frequency estimation problem, based on which the proposed \gls{p2cp} pilot design was developed. By exploiting the proposed pilot structure, the \gls{2d}-\gls{am} algorithm was employed to estimate the channel parameters with low computational complexity. Simulation results demonstrated that the proposed pilot design achieves equal or lower \gls{papr} than existing \gls{ep}-based pilot designs while substantially reducing channel-estimation complexity relative to \gls{epsbl}. Furthermore, the proposed method was  evaluated by considering the effects of inter-antenna interference cancellation iterations, channel-path interference cancellation iterations, and pilot \gls{cp} length on the channel estimation performance. 

Readers interested in alternative pulse-shaping schemes may extend the proposed channel estimation framework to scenarios beyond rectangular pulse shaping, as investigated in~\cite{Wei9321356WindowDesign,Wei9500798WindowDesign}. In addition, providing a rigorous theoretical justification for the approximation in~\eqref{eq:apprx W} remains an important topic for future research.

\section*{Acknowledgment}
This work was conducted within the MiFuture project, which has received funding from the European Union's Horizon Europe Marie Skłodowska-Curie Actions Doctoral Network (MiFuture, HORIZON-MSCA-2022-DN-01) under Grant Agreement No. 101119643. This work was also partially supported by national funds through FCT -- Fundação para a Ciência e a Tecnologia, I.P., under project UID/50008/2025 (Instituto de Telecomunicações), DOI: https://doi.org/10.54499/UID/50008/2025.

AI-assisted tools were used exclusively for grammar correction, proofreading, and language polishing of text originally written by the authors. No AI tools were used to generate the scientific or technical content of this manuscript.

\bibliography{references}
\bibliographystyle{IEEEtran}

\begin{IEEEbiography}[{\includegraphics[width=1in,height=1.25in,clip,keepaspectratio]{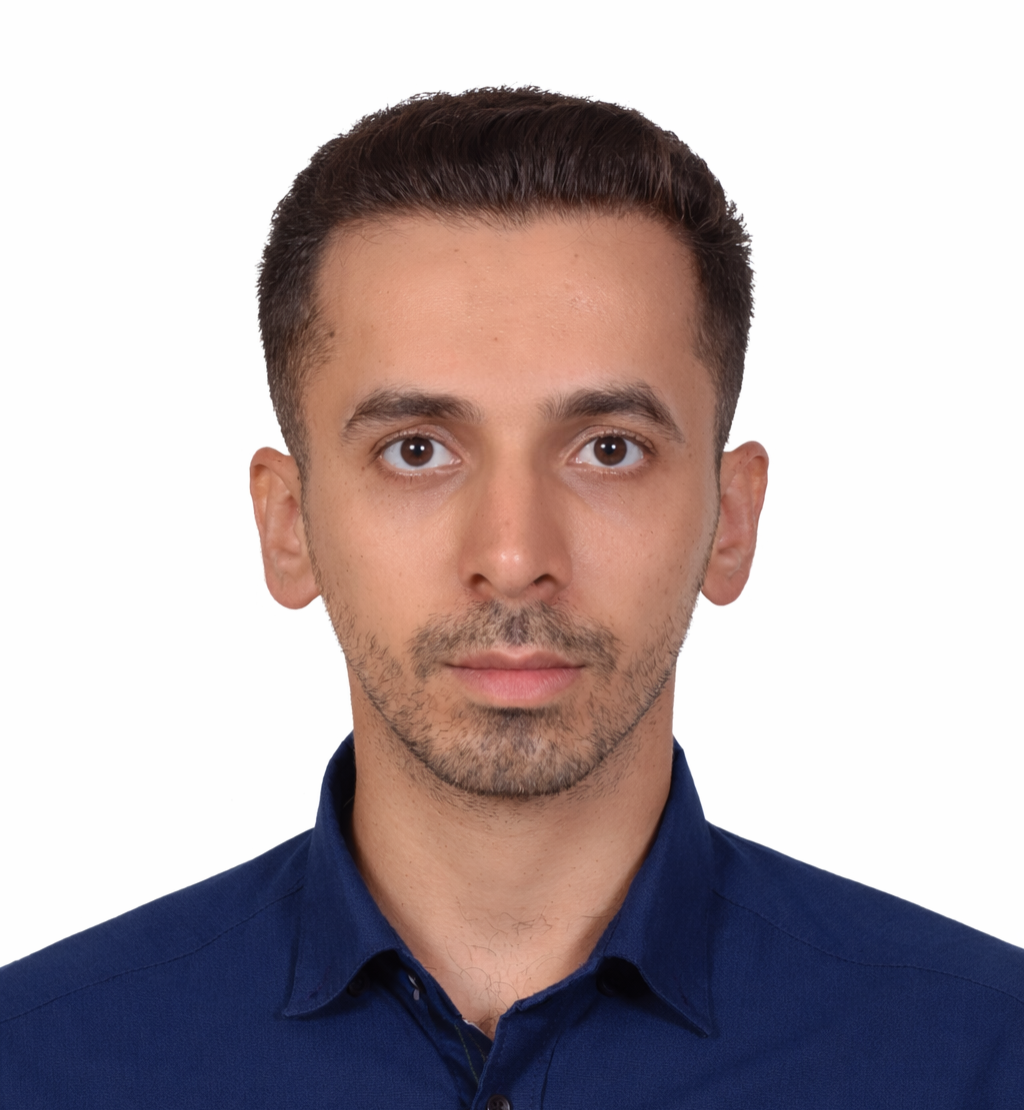}}]{Omid Aghda }
	(Student Member) received the B.Sc. degree in Electrical Engineering from Yazd University, Yazd, Iran, in 2020, and the M.Sc. degree in Electrical Engineering, with a specialization in Telecommunications Systems, from Isfahan University of Technology, Isfahan, Iran, in 2023. He is currently pursuing the Ph.D. degree with the Instituto de Telecomunicações and the NOVA School of Science and Technology (FCT NOVA), NOVA University Lisbon, Portugal, as part of the Marie Skłodowska-Curie Doctoral Network MiFuture. His research interests include signal processing for wireless communications, channel estimation, pilot design, and data detection for next-generation communication systems.
\end{IEEEbiography}
\begin{IEEEbiographynophoto}{Michal Szcachor }
	received a PhD in theoretical physics and a M.Sc. degree in Telecommunications and Electronics Engineering. He has extensive experience in wireless communications and physical layer technologies. He collaborated and completed an internship at ESA's ESTEC. He is the author of several grants, bachelor's theses, and master's theses in telecommunications and signal processing. He has worked at Nokia in Wrocław since 2013, where he focuses on the physical layer aspects of cellular communication systems, with a particular focus on the Physical Random Access Channel (PRACH). His research and engineering activities include signal detection, machine learning methods in wireless communications, and the development of physical layer algorithms.
	His most recent research includes machine learning methods for PRACH detection in NR networks. His research interests also include advanced wireless communication systems, including satellite communications, channel estimation, positioning, OTFS modulation, and machine learning techniques for future wireless networks.
\end{IEEEbiographynophoto}
\begin{IEEEbiography}[{\includegraphics[width=1in,height=1.25in,clip,keepaspectratio]{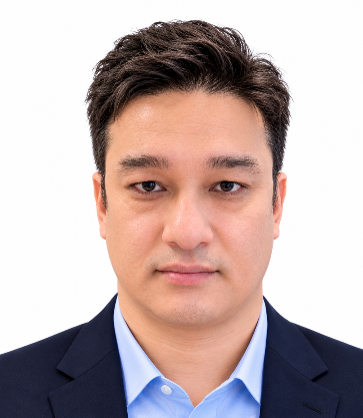}}]{Robin Shrestha }
	is currently a System Architect for L1 algorithms at Nokia, Wroclaw, Poland, where he has been working since December 2020. His work focuses on physical-layer and Layer-1 receiver architecture and algorithm design for LTE, 5G NR, and emerging 6G systems, with technical ownership across PUSCH, PDSCH, PRACH, PUCCH, and related areas. From 2017 to 2020, he was a Senior System Engineer at Nokia, where he did R\&D, evaluation, and optimization of various PHY/L1 algorithms for LTE and early 5G NR modem features
	Before joining Nokia, he served as a Senior Lecturer at the National College of Engineering, Tribhuvan University, Nepal, from 2016 to 2017, and as an Independent Consultant for the Nepal Telecommunication Authority in 2017. From 2014 to 2016, he was a Postdoctoral Research Fellow at Yonsei University, South Korea.
	Robin Shrestha received the M.Sc. degree in Telecommunication Engineering from Korea Aerospace University, South Korea, in 2009, and the Ph.D. degree in Information and Communication Engineering from Inha University, South Korea, in 2014, where he received the Dean’s Award for Excellence in Ph.D. Research from Inha University.
	His research interests include physical-layer algorithms, wireless receiver design, MIMO, OFDM, OTFS, 5G NR, 6G radio systems, AI/ML-assisted PHY design, synchronization, channel estimation, equalization, interference mitigation, and standardization-oriented wireless system architecture. He has authored journal and conference papers in wireless communications and holds a Korean patent related to interference alignment in MIMO interference channels.	
\end{IEEEbiography}
\begin{IEEEbiography}[{\includegraphics[width=1in,height=1.25in,clip,keepaspectratio]{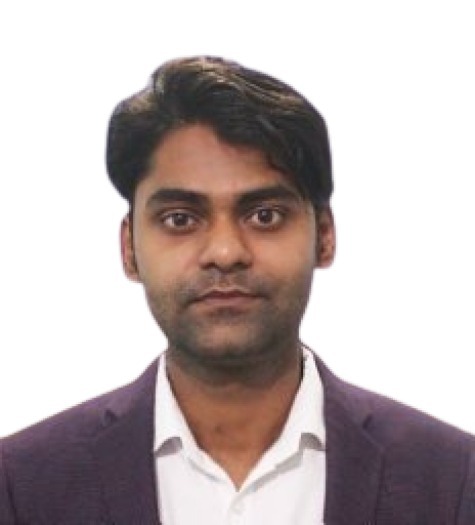}}]{Mohd Adnan}
	(Student Member, IEEE) received the B.Tech. degree in electrical engineering from the Sam Higginbottom Institute of Agriculture, Technology and Sciences, Allahabad, India, in 2016. He finished his master’s degree in information and communication engineering with the School of Communication and Information Engineering, Chongqing University of Post and Telecommunication, Chongqing, China, in 2021. Currently, he is pursuing his PhD in electrical engineering at the University of Aveiro, Portugal.
\end{IEEEbiography}
\begin{IEEEbiography}[{\includegraphics[width=1in,height=1.25in,clip,keepaspectratio]{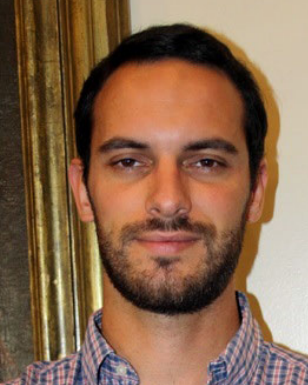}}]{João Guerreiro }
	(Member, IEEE) received the M.Sc. and Ph.D. degrees in electrical and computer engineering from the Faculdade de Ciências e Tecnologias da Universidade Nova de Lisboa (FCT-UNL), in 2012 and 2016, respectively. He is currently an Assistant Professor at FCT-UNL and a Researcher at the Instituto de Telecomunicações. Since 2013, he has been actively involved in scientific research in wireless communications, including signal processing, transceiver design, and channel modeling. He has published over 30 journal articles, 60 conference articles (one best paper award), three patents (granted or pending), and two book chapters. He has participated in several national and international research projects in the last few years. He is an Editor of IEEE Communications Letters.
\end{IEEEbiography}
\begin{IEEEbiography}[{\includegraphics[width=1in,height=1.25in,clip,keepaspectratio]{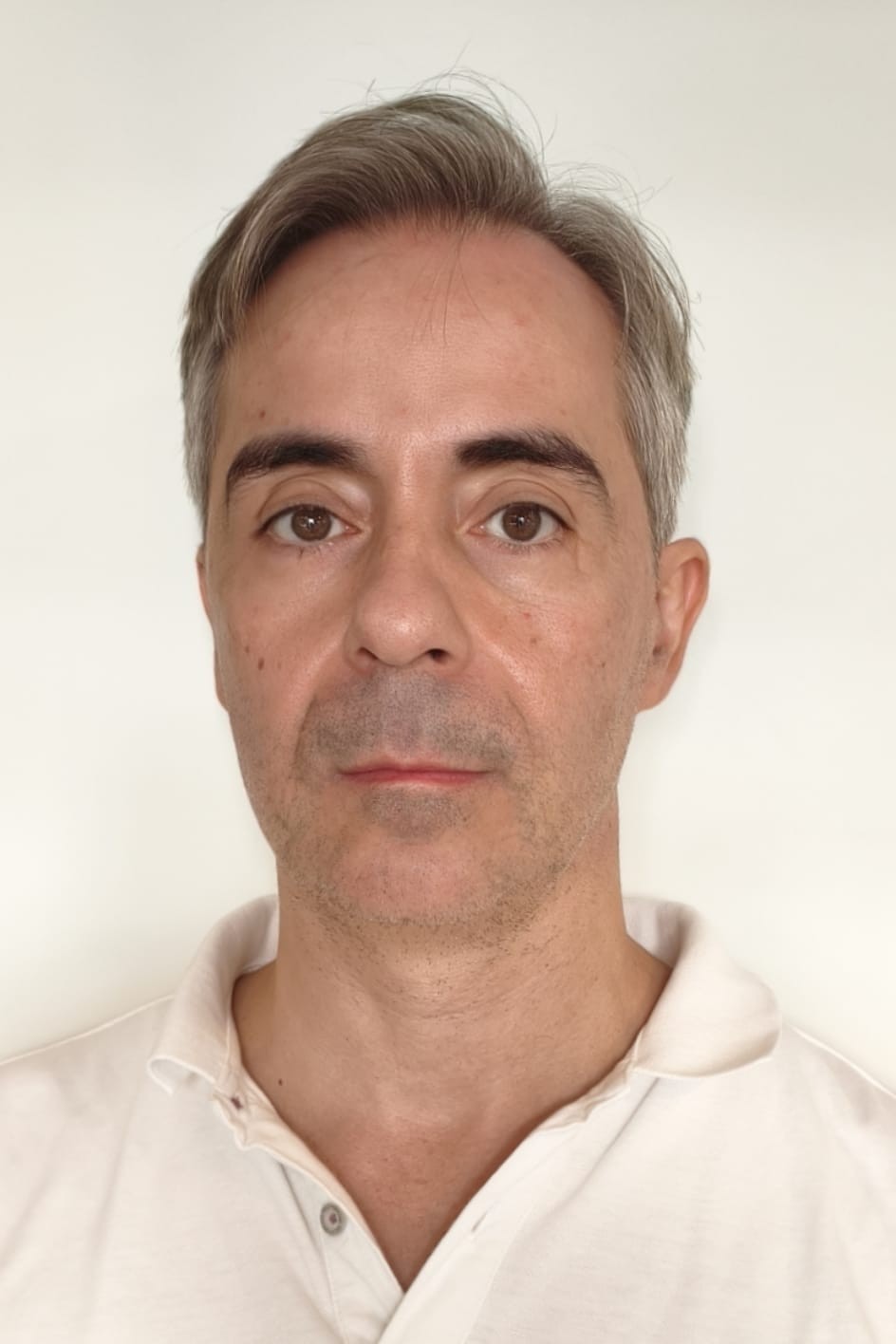}}]{Nuno M. B. Souto }
	(S’04-M’13-SM’16) graduated in aerospace engineering - avionics branch, in 2000 in Instituto Superior Técnico, Lisbon, Portugal, received his Ph.D. in 2006 and his Habilitation in 2021. From November 2000 to January 2002 he worked as a researcher in the field of automatic speech recognition for Instituto de Engenharia e Sistemas de Computadores, Lisbon Portugal. He joined the ISCTE- University Institute of Lisbon, as an assistant professor in 2006. He is a researcher at IT (Instituto de Telecomunicações), Portugal, since 2002 and has been involved in several international research projects and many national projects. His research interests include wireless networks, signal processing for communications, multicarrier communications, frequency domain equalization, channel coding, modulation, channel estimation, synchronization, MIMO schemes, wireless sensor networks, unmanned aerial vehicles, mmWave/terahertz communications, machine learning for wireless communications and molecular communications. He is a member of the IEEE Communications Society and the IEEE Signal Processing Society.
\end{IEEEbiography}
\begin{IEEEbiography}[{\includegraphics[width=1in,height=1.25in,clip,keepaspectratio]{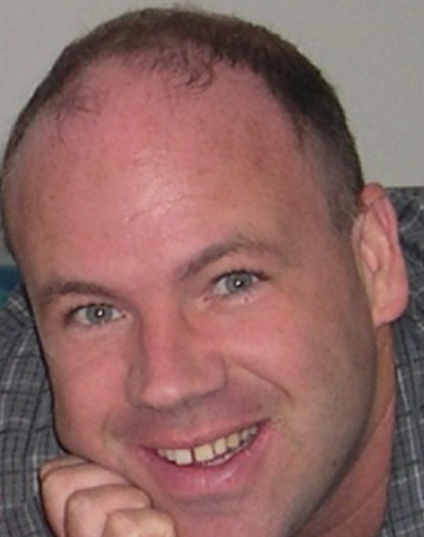}}]{Rui Dinis }
	(Senior Member, IEEE) received the Ph.D. degree from the Instituto Superior Técnico (IST), Technical University of Lisbon, Portugal, in 2001, and the Habilitation degree in telecommunications from the Faculdade de Ciencias e Tecnologia (FCT), Universidade NOVA de Lisboa (UNL), in 2010. In 2003, he was an Invited Researcher at Carleton University, Ottawa, Canada. From 2001 to 2008, he was an Assistant Professor at IST. He is currently a Full Professor at FCT, UNL. He was a Researcher at the Centro de Análise e Processamento de Sinal (CAPS), IST, from 1992 to 2005, and a Researcher at the Instituto de Sistemas e Robótica (ISR), from 2005 to 2008. Since 2009, he has been a Senior Researcher at the Instituto de Telecomunicações (IT). His research interests include transmission, estimation, and detection techniques for wireless communications. He is a VTS Distinguished Speaker and a ComSoc Distinguished Lecturer. He is or was an Editor of IEEE Transactions on Wireless Communications, IEEE Transactions on Communications, IEEE Transactions on Vehicular Technology, IEEE Open Journal of the Communications Society, and Physical Communication (Elsevier). He was also a guest editor for several special issues.
\end{IEEEbiography}

\vfill

\end{document}